\documentclass[aps,prx,reprint,groupedaddress,nofootinbib]{revtex4-2}
\usepackage{amsmath,amssymb,graphicx,booktabs}
\usepackage[colorlinks=true,allcolors=black]{hyperref}
\newcommand{\id}{\mathbb I}
\newcommand{\tr}{\operatorname{tr}}

\newcommand{\ep}{\varepsilon}

\newcommand{\CC}{\mathcal C}
\newcommand{\Sloc}{\mathcal S_{\rm loc}}
\begin{document}
\lefthyphenmin=3\relax
\righthyphenmin=3\relax

\title{Phase compensation and rigidity in holonomic gates under local timing constraints}
\author{Kuo Hai}
\email{ron.khai@gmail.com}
\author{Junhao Huang}
\affiliation{Department of Physics and Key Laboratory of Low-dimensional Quantum Structures and Quantum Control of Ministry of Education, Hunan Normal University, Changsha 410081, China}

\begin{abstract}
Two holonomic gates can give orthogonal outputs in opposite orders even when both rotation angles are wrong. We realize this compensation by varying only the waits between fixed field ramps. In a four-level system with a common excitation gap, we consider the shortest loops that distinguish the orders perfectly in the adiabatic limit. Under a fixed speed cap, compensation requires a peak sensitivity to local delays of order $N^{-3}$ in the time budget $N$. For a response of smaller order, both angles overshoot. We prove a contrast loss of at least order $N^{-4}$ and construct pulses attaining this power. For calibrated perpendicular axes, a fixed input reveals errors hidden by input optimization.
\end{abstract}
\maketitle

\section{Introduction}
Tests of non-Abelian geometric phases compare the states obtained by traversing two loops in opposite orders \cite{wz,zhang,abdu}. If the two outputs are orthogonal, a single measurement distinguishes the orders perfectly. Does it also certify each gate?

At finite speed the occupied subspace can depart from the instantaneous spectral subspace \cite{florio,rigolin}. During a pause the spectral projector stands still while the ground and excited amplitudes acquire a relative phase. The next ramp can bring all the population back and leave a rotation error. We find that two such errors can compensate exactly, even when each gate has zero relative dynamical phase over the cycle \cite{sjo,proj,liu,zhao}.

Geometric length bounds constrain the cost of a prescribed holonomy \cite{tan,hor,time,iso}. Pulse design can suppress systematic errors \cite{joh,monitor,composite,dong} or filter time-dependent noise \cite{green,filter}. Here a single extra delay can occur anywhere along either path. We ask whether allowing the two rotation errors to compensate makes the gate pair less sensitive to that delay.

In our first preprint \cite{timing} each gate had to match its spectral holonomy. The sensitivity threshold on the shortest paths scaled as the inverse cube of time at fixed speed cap [Eq.~(25) therein]. That result leaves open the cost of distinguishing the orders with two incorrect gates. For a four-level Yang Hamiltonian \cite{yang,sugawa} we show why the cubic threshold survives. When the response decays faster, the leading excitation is common to both channels. Both gates overshoot and the optimized contrast falls.
\section{A pair of shortest loops}
\subsection{The order signal}
Let $G_1,G_2$ be qubit gates. We compare the outputs for a common input $\rho$ and maximize their trace-norm difference. Write $U=G_2G_1$, $U'=G_1G_2$ and $u=\tr(U^\dagger U')/2$. Then
\begin{align}
 \CC&=\max_\rho\|U\rho U^\dagger-U'\rho U'^\dagger\|_1
 =2\sqrt{1-u^2},\nonumber\\
 u&=1-2\sin^2 a_1\sin^2 a_2\,|\mathbf n_1\times\mathbf n_2|^2 .
 \label{eq:order}
\end{align}
The relative unitary has determinant one, so the minimum output overlap is the distance $|u|$ from its eigenvalue chord to the origin \cite{acin}. The second line follows by writing the gates, up to scalar phases, as $e^{ia_j\mathbf n_j\cdot\boldsymbol\sigma}$ with folded half-angles $0\le a_j\le\pi/2$. Orthogonal outputs give $\CC=2$. For perpendicular axes this fixes only the product $\sin a_1\sin a_2$.

\begin{figure*}[t]
\centering\includegraphics[width=.945\textwidth]{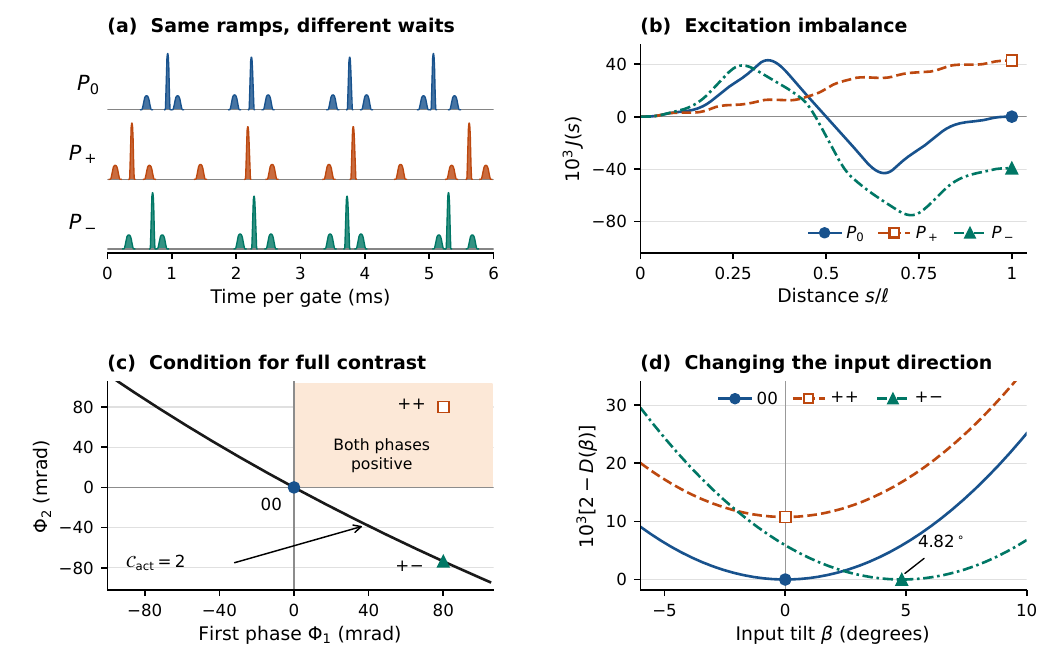}
\caption{\label{fig:mechanism}Phase compensation by waiting. (a) Identical ramps with different waits. Speeds are offset for clarity. At a 2-kHz gap each gate lasts 6 ms. (b) The final imbalance $J(\ell)$ sets the sign of $\Phi$. (c) The black curve gives full contrast. The shaded quadrant shows the signs forced by weak local response. Labels assign pulses to axes in a fixed order. (d) Tilting the input from $+X$ toward $+Z$ changes the output distance $D(\beta)$ for the axes in Sec.~V.}
\end{figure*}
\subsection{One field specifies and drives the gates}
Write $q=(q_1,q_2,\mathbf r)$ on the unit four-sphere and use Pauli matrices $X,Y,Z$ in each of two factors. Set
\begin{align}
 \Gamma(q)&=q_1 Z\otimes\id+q_2 X\otimes\id+
             Y\otimes(\mathbf r\cdot\boldsymbol\sigma),\nonumber\\
 H&=-\hbar\Omega\Gamma(q)/2,\qquad
 P=[\id+\Gamma(q)]/2 .
 \label{eq:H}
\end{align}
Equation~\eqref{eq:H} includes the spin-$3/2$ quadrupole geometry \cite{budich}. The two doublets have a fixed gap $\hbar\Omega>0$. Each loop starts and ends at $q=(1,0,\mathbf 0)$, where the second factor carries the qubit. Choose a frame $V_0$ for the ground doublet there. Parallel transport of this frame in $P$ defines the spectral gate $W_i$. The frame $\Psi$ driven by $H$ starts at $V_0$. Population return means $\Psi(T_i)=V_0G_i$ for some unitary $G_i$. Phase matching requires $G_i=e^{i\chi_i}W_i$. We distinguish the spectral contrast $\CC_{\rm sp}$ of the $W_i$ from the actual contrast $\CC_{\rm act}$ of the $G_i$.

We require $\CC_{\rm sp}=2$ and minimize the total field length $L=\sum_i\int_i ds$, $ds=|dq|=2\|dP\|_{\rm op}$. A spectral eigenline acquiring phase $a$ costs at least $c(a)=2\sqrt{a(2\pi-a)}$ in this length convention \cite{hor,iso}. Combining the two bounds with Eq.~\eqref{eq:order} gives the minimum \cite{timing}
\begin{equation}\label{eq:star}
 a_*=\arcsin 2^{-1/4},\qquad L_*=2c(a_*)=9.190110\ldots .
\end{equation}
At equality both half-angles are $a_*$ and the axes are perpendicular. Each loop is a circle. Put $c_0=1-a_*/\pi$, $s_0=\sqrt{1-c_0^2}$ and $\ell=c(a_*)=2\pi s_0$. An explicit pair is
\begin{equation}\label{eq:circle}
 \begin{aligned}
 q_1&=c_0^2+s_0^2\cos\phi,\quad q_2=c_0s_0(1-\cos\phi),\\
 \mathbf r&=s_0\sin\phi\,\mathbf n_i,\qquad 0\le\phi\le2\pi .
 \end{aligned}
\end{equation}
The two eigenstates along $\mathbf n_i$ belong to separate two-level sectors. Their spectral phases are $\pm a_*$. Return preserves the axis but allows the half-angle $A_i$ to vary (Supplemental Material, Sec.~A \cite{sm}).

\subsection{A local delay and a uniform stretch}
Use gap time $\tau=\Omega t$ and bound the duration of one ordering by $\Omega(T_1+T_2)\le\pi N$. Take $ds/d\tau\le V$. Waiting uses time but no length. Insert a delay $\delta$ in gap units at $\tau_0$. With $K=\Psi^\dagger\Gamma\Psi$ and $K_0=K-\tr(K)\id/2$, the final frame overlap is
\begin{equation}\label{eq:hold}
 \Psi_{\rm nom}^\dagger\Psi_{\rm pert}
 =\cos(\delta/2)\id+i\sin(\delta/2)K(\tau_0).
\end{equation}
The two evolutions after the delay cancel in the overlap. The largest first-order relative eigenphase shift per unit delay is $\Sloc=\max_\tau\|K_0(\tau)\|_{\rm op}$. We impose $\Sloc\le\ep$ on each gate. The component orthogonal to the nominal final subspace describes leakage. We quantify it separately in Sec.~IV.

A uniform stretch adds the responses at all times. In the circular sectors $K$ stays diagonal, so
\begin{equation}\label{eq:int}
 \int_0^{\Omega T_i} K_0\,d\tau=0
\end{equation}
cancels this rotation to first order and makes the integrated dynamical phase common to both columns. At return the two columns are cyclic states. Subtracting their dynamical phases gives the geometric phases of the actual rays \cite{aa,hai}. Their difference is the logical phase, which may still differ from the spectral prediction.

\section{Compensation by waiting}
\subsection{What survives population return}
Consider one loop. Remove the common drift and use parallel frames for the ground and excited lines. For a sector with spectral phase $-\lambda a_*$, $\lambda=\pm1$, denote the amplitudes by $a_\lambda,b_\lambda$, initially $1,0$. In arclength they obey \cite{timing}
\begin{equation}\label{eq:sector}
 a_\lambda'=-\bar F b_\lambda/2,\quad
 b_\lambda'=F a_\lambda/2-i\lambda\kappa b_\lambda ,
\end{equation}
where $F=e^{i\tau(s)}$ and $\kappa=c_0/s_0$. A wait changes the phase of the next drive. Differentiating $\bar a_-a_++\bar b_-b_+$ eliminates $F$. At return define $e^{-i\Phi}=\bar a_-(\ell)a_+(\ell)$, so that $A=a_*+\Phi/2$ near the target. Then
\begin{equation}\label{eq:phase}
 e^{-i\Phi}-1=-2i\kappa\int_0^\ell\bar b_-b_+\,ds .
\end{equation}

In the tangent phase convention of Sec.~A.3 of the Supplemental Material, define the common and difference amplitudes $b_{\rm c,d}=(b_+\pm b_-)/2$. Equation~\eqref{eq:phase} gives
\begin{align}
 J(s)&=\int_0^s(|b_{\rm c}|^2-|b_{\rm d}|^2)\,ds',\nonumber\\
 \sin\Phi&=2\kappa J(\ell).
 \label{eq:weight}
\end{align}
On the branch $|\Phi|<\pi/2$, whichever amplitude carries more integrated weight sets the sign of the error. The signed splitting $k=|b_+|^2-|b_-|^2=4\operatorname{Re}(\bar b_{\rm c}b_{\rm d})$ enters Eq.~\eqref{eq:int} through $\int k\,d\tau$. During a wait this integral can grow while $J$ stands still. Once the field moves again, the new drive phase changes how the two amplitudes interfere.

\subsection{Three schedules with identical ramps}
For $N=48$ and $V=2$ we fix the angles, profiles and widths of twelve ramps on each circle. Only the thirteen waits change [Fig.~\ref{fig:mechanism}(a)]. The peak speed is $1.003$ for all schedules. Each returns both columns and satisfies Eq.~\eqref{eq:int}. The phase shifts for $P_0,P_+,P_-$ are $0,+80$ and $-73.5245\ldots$ mrad. Section B of the Supplemental Material certifies the three continuous-time solutions.

The difference amplitude carries half the weight for $P_0$, one tenth for $P_+$ and more than half for $P_-$ [Fig.~\ref{fig:mechanism}(b)]. Assign one schedule to each axis and keep the assignments fixed when reversing the order. For $00$ and $+-$ the actual angles satisfy
\[
 \sin(a_*+\Phi_1/2)\sin(a_*+\Phi_2/2)=1/\sqrt2 .
\]
Both pairs give full contrast [Fig.~\ref{fig:mechanism}(c)]. Only $00$ implements both spectral gates. The asymmetric value of the negative shift follows from this nonlinear constraint. Equal positive shifts instead give $\CC_{\rm act}=1.98925$.

Of the three schedules, $P_+$ has the smallest sampled peak response ($0.01076$) and the largest absolute phase error. A small $k$ constrains the interference term. Matching the gate requires the two integrated weights in Eq.~\eqref{eq:weight} to be equal.

\begin{figure*}[t]
\centering\includegraphics[width=.955\textwidth]{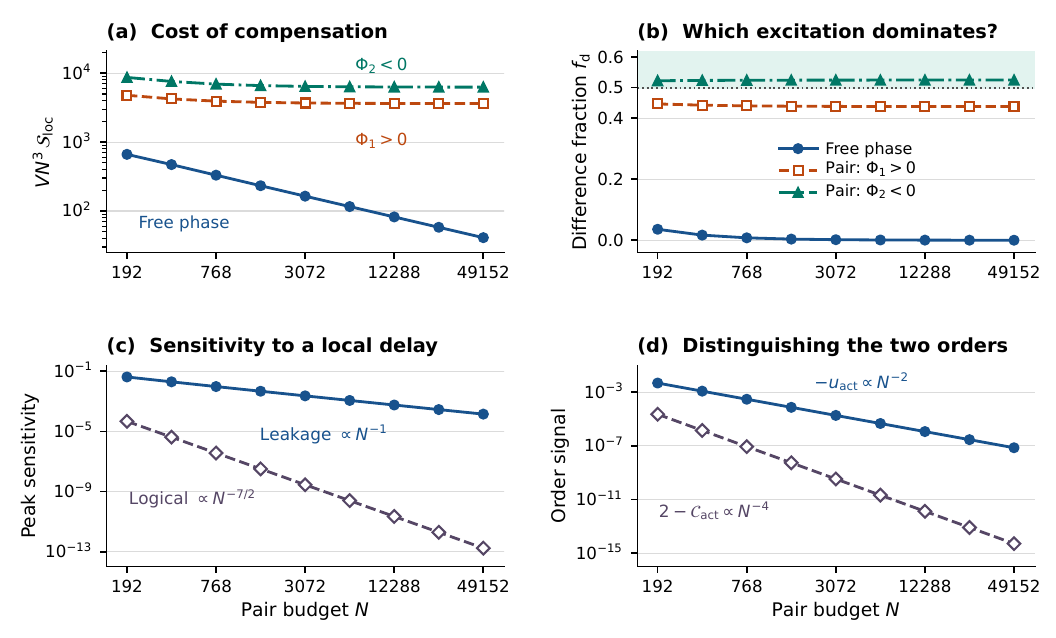}
\caption{\label{fig:scaling}Compensation and rigidity at identical ramp widths ($V=2$). (a) Scaled logical response of the compensating gates and a gate with free phase. The latter tends to zero but is still about 41 at the largest budget. (b) The difference fraction straddles $1/2$ for the pair. For the free-phase schedule, (c) compares the two sensitivities and (d) shows the negative half-trace and contrast loss when both gates use that schedule. Lines join numerical solutions with return and integrated cancellation.}
\end{figure*}

\section{Why the two errors acquire the same sign}
\subsection{Phase rigidity}
Consider any pair of shortest spectral loops with $\CC_{\rm sp}=2$ and exact population return. Let $N\to\infty$ with
\begin{equation}\label{eq:small}
 \xi=\ep VN^3\longrightarrow0 .
\end{equation}
The cap $0<V<\infty$ can grow or shrink with $N$. The schedules can be different, with arbitrary stops and no periodicity requirement. Integrated cancellation is optional.

For a gate with excitation weight
$R^2=\int_0^\ell(|b_+|^2+|b_-|^2)\,ds$, we find
\begin{equation}\label{eq:rigid}
 \boxed{\ \Phi=\kappa R^2[1+O(\sqrt{\xi})],\qquad
 N^{-1}\lesssim R\lesssim\xi^{1/4}.\ }
\end{equation}
The estimate is uniform over schedules and speed caps. Reversing a circle exchanges the sectors and preserves the excess of the folded angle. Writing $r=R_1^2+R_2^2$, we obtain
\begin{align}
 u_{\rm act}&=-\kappa\cot a_*\,r[1+O(\sqrt{\xi})],\nonumber\\
 2-\CC_{\rm act}&=\kappa^2\cot^2 a_*\,r^2[1+O(\sqrt{\xi})]
 \gtrsim N^{-4}.
 \label{eq:loss}
\end{align}
Each angle error is at least of order $N^{-2}$. The contrast is stationary at its maximum, masking the linear shift.

\subsection{Why weak local response fixes the sign}
To see how the population constraint restricts the drive, let $w=(b_+\bar a_+-b_-\bar a_-)/2$ be half the difference of transition coherences. Where $w$ is nonzero write $\theta=\arg w$. Equation~\eqref{eq:sector} gives
\begin{equation}\label{eq:turn}
 \frac{dk}{ds}=2|w|\cos(\tau-\theta),\qquad
 \left|\frac{d\theta}{d\tau}\right|\le
 \frac{C\ep V}{|w|^2}.
\end{equation}
Where $|w|$ is appreciable, its phase turns slowly while the drive phase advances. Between zeros of the cosine, $k$ moves in one direction. With $|w|\sim R$, packing an advance $b$ next to a zero takes time at least $b/V$ and changes $k$ by order $Rb^2/V$ or more. With $R\gtrsim N^{-1}$ and typical advance $b\sim N^{-1}$ this gives the cubic scale.

At a zero of $w$ the phase is undefined. Counting excursions above a variable amplitude threshold gives a bound that survives arbitrarily many zeros (Supplemental Material, Sec.~C). The fraction of excitation in the difference amplitude satisfies
\[
 f_{\rm d}=\frac{\int |b_{\rm d}|^2ds}
 {\int (|b_{\rm c}|^2+|b_{\rm d}|^2)ds}
 =O(\sqrt{\xi}).
\]
The two fractions in a compensating pair must straddle $f_{\rm d}=1/2$. In the small-response limit both gates approach $f_{\rm d}=0$. No redistribution of waits within the budget can then reverse the sign in Eq.~\eqref{eq:weight}.
\subsection{The cost of exact compensation}
On the same shortest loops require exact return and Eq.~\eqref{eq:int} on each gate. Let $E_{\rm comp}$ be the infimum of the larger peak response at $\CC_{\rm act}=2$ with $\Phi_1\Phi_2<0$, $|\Phi_i|<\pi/2$, and $0<A_i<\pi/2$. For fixed $V>0$,
\begin{equation}\label{eq:cost}
 E_{\rm comp}(N,V)=\Theta\!\left(\frac{1}{VN^3}\right).
\end{equation}
Equation~\eqref{eq:rigid} excludes opposite signs even for arbitrarily small errors. Thus compensation and individual matching \cite{timing} have the same cost in powers of $N$. Their optimal coefficients may differ.

We divide each circle into $m=\lfloor N/12\rfloor$ cells of length $b=\ell/m$. The field advances by fractions close to $1/4,1/2,1/4$ near gap phases $2\pi,3\pi,4\pi$ \cite{timing}. Ramp widths in the ratio $2:1:2$ cancel the leading effect of the pulse duration on one excitation quadrature. Adjusting the advances and ramp centers gives $\Phi_1=\kappa\ell b^2/192$ and the exact compensating $\Phi_2$ [Fig.~\ref{fig:scaling}(a),(b)]. Both errors are of order $N^{-2}$. Simply reversing the first error would miss the compensation curve.

With the same widths and no phase target we obtain $\Sloc=O(1/(VN^{7/2}))$ and $N^2\Phi\to3\kappa\ell^3/2$. Using this schedule on both axes attains the loss exponent in Eq.~\eqref{eq:loss} [Fig.~\ref{fig:scaling}(d)]. Shorter waits and narrower ramps improve the upper bound for compensation (Supplemental Material, Sec.~D.9).

\subsection{Leakage and the moving qubit subspace}
A delay can leave the logical rotation unchanged and still transfer amplitude out of the qubit \cite{lu,wood}. For an input in sector $\lambda$ with instantaneous excitation $p_\lambda=|b_\lambda|^2$, the final leakage probability is $4p_\lambda(1-p_\lambda)\sin^2(\delta/2)$ [Eq.~\eqref{eq:hold}]. The leakage amplitude has slope in norm $l_\lambda=\sqrt{p_\lambda(1-p_\lambda)}$ at $\delta=0^+$. Four times $l_\lambda^2$ is the quantum Fisher information for this input \cite{qfi}.

The largest slope over inputs equals the speed of the occupied projector $Q=\Psi\Psi^\dagger$ in gap time. Write $\mathcal L_{{\rm pk},i}=\max_{\tau}\|\partial_\tau Q_i\|_{\rm op}$. With exact return, commuting compressions and Eq.~\eqref{eq:int}, the actual gate is the holonomy of $Q_i$ up to a phase. Applying the length bound to these paths gives
\begin{equation}\label{eq:leak}
 \CC_{\rm act}=2\quad\Longrightarrow\quad
 \max_i\mathcal L_{{\rm pk},i}\ge\frac{\ell}{\pi N}\simeq\frac{1.463}{N}.
\end{equation}
The paths need not be shortest. A speed cap strengthens the bound (Supplemental Material, Sec.~C.6).

On the shortest circles in the regime of Eq.~\eqref{eq:small}, the contrast falls short of two. Here $\Phi\sim\kappa\sum_\lambda\int l_\lambda^2\,ds$ since $p_\lambda\to0$ uniformly. Each gate has $\mathcal L_{\rm pk}\gtrsim N^{-1}$ even without Eq.~\eqref{eq:int}. The free-phase schedules attain this power while $\Sloc$ falls as $N^{-7/2}$ at fixed $V$ [Fig.~\ref{fig:scaling}(c) and Supplemental Material, Secs.~C and D].
\subsection{Which assumptions enforce the sign?}
At $L_*$ with full spectral contrast, both horizontal eigenvectors of each rank-two projector loop saturate their length bounds. Each moves in a fixed complex plane orthogonal to the other. In any finite dimension, an invariant active space with a common gap therefore gives Eq.~\eqref{eq:sector} (Supplemental Material, Sec.~A). For a varying gap use $d\tau=\Omega(t)dt$.

A splitting of order $1/N$ can accumulate a finite phase. Section F of the Supplemental Material gives a family that matches both gates at vanishing scaled energy response, with a shrinking speed cap and nonzero integrated energy difference.

For four levels the loss bound survives small nonplanar departures. It holds for the full coherent outputs without intermediate reset when $L-L_*=o(N^{-2})$, $2-\CC_{\rm sp}=o(N^{-4})$ and each terminal leakage amplitude is $o(N^{-1})$ in the same limit (Supplemental Material, Sec.~E). An axis tilt costing order $N^{-4}$ in spectral contrast can restore full actual contrast.
\section{Reading the two phases}
\begin{figure}[t]
\centering\includegraphics[width=.98\columnwidth]{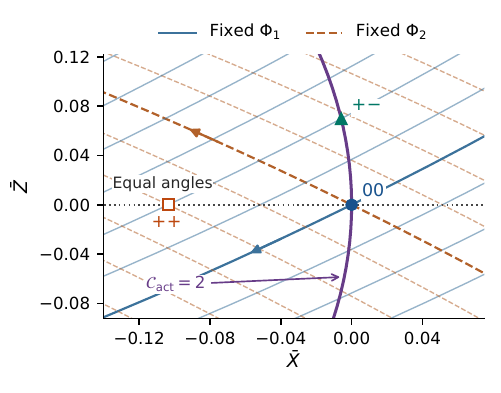}
\caption{\label{fig:map}Reading the phases from a fixed $+X$ input. The grid spacing is 40 mrad in each phase. Arrows on the zero-phase lines show the other phase increasing. The full-contrast curve intersects the equal-angle line at $00$.}
\end{figure}
Prepare $+X$ for both orders on the calibrated axes $\mathbf n_{1,2}=(\hat x\pm\hat z)/\sqrt2$. For coherent return the mean output polarizations are
\begin{equation}\label{eq:read}
 \begin{aligned}
 \bar X&=u_{\rm act}-\sin^2(A_1-A_2),\\
 \bar Z&=\sin^2 A_1-\sin^2 A_2 .
 \end{aligned}
\end{equation}
These means determine both half-angles uniquely for $\pi/4<A_i<\pi/2$ [Fig.~\ref{fig:map}]. To first order $\bar X$ measures $-\cot a_*(\Phi_1+\Phi_2)$ and $\bar Z$ measures $\sin(2a_*)(\Phi_1-\Phi_2)/2$. The optimized contrast responds only quadratically to the sum at leading order.

\begin{center}
\begin{tabular}{lrrrr}
\toprule
Pair & $\CC_{\rm act}$ & $D(+X)$ & $\bar X$ & $\bar Z$\\
\midrule
$00$ &2 &2 &0 &0\\
$++$ &1.98925 &1.98925 &$-0.10354$ &0\\
$+-$ &2 &1.99411 &$-0.00588$ &0.06970\\
\bottomrule
\end{tabular}
\end{center}
The fixed-input trace norm $D(+X)$ retains information lost in optimizing the preparation. With $p_i=\sin^2 A_i$,
\begin{equation}\label{eq:fixed}
 1-\tfrac14D(+X)^2=u_{\rm act}^2+2p_1p_2\sin^2(A_1-A_2).
\end{equation}
On this branch $D(+X)=2$ if and only if $A_1=A_2=a_*$, since both terms must vanish. For $+-$, tilting the input by $4.82^\circ$ toward $+Z$ restores perfect discrimination [Fig.~\ref{fig:mechanism}(d)].

If only perpendicularity is known, a common rotation of the axes can hide both errors at fixed input. Another test measures the polarization $d_j$ along the input after $j$ identical coherent applications of $G_2G_1$. With exact return, known full actual contrast and $d_1\ne1$, the ratio $(1-d_2)/[4(1-d_1)]$ equals $(1-1/\sqrt2)^2$ precisely for matched half-angles. This leaves the absolute directions undetermined.

Even a small departure from perpendicularity matters. At $90.239^\circ$ both ordered products can reproduce those of $00$ on every logical input despite two wrong angles. The spectral contrast loss is only $3.03\times10^{-10}$ (Supplemental Material, Sec.~G).

\section{Discussion}
For the compensating pair in Fig.~1, optimizing the input hides two rotation errors. On calibrated perpendicular axes, keeping the input along the bisector exposes both errors through the signed polarizations in Eq.~\eqref{eq:read}.

A local delay probes the difference in excited populations. Once this difference is small enough on the shortest loops, the excitation shared by both channels forces both gates to overshoot. That same excitation still permits leakage. Even at perfect contrast the occupied subspace must move fast enough to complete both gates, giving the leakage bound in Eq.~\eqref{eq:leak}.
\begin{acknowledgments}
This work was supported by the National Natural Science Foundation of China (Grants No. 12375012 and No. 12247105), the Hunan Provincial Major Sci-Tech Program (Grants No. 2023zk1010 and No. XJ2302001), and the Scientific Research Fund of the Hunan Provincial Education Department (Grant No. 22A0032).
\end{acknowledgments}

\paragraph*{Data availability.}
The pulse schedules, numerical data, interval checks, and code accompany the Supplemental Material.

\paragraph*{Conflicts of interest.}
The authors declare no conflicts of interest.

\subsection*{AI Use Disclosure}
The authors conceived the study and directed the analysis. OpenAI ChatGPT and Codex (GPT-6 for the final revision) assisted with derivations, literature comparisons, code, figures, and drafting. The authors checked the results by hand calculations, interval arithmetic, and direct time evolution.

\end{document}


\lefthyphenmin=3\relax
\righthyphenmin=3\relax

\title{Supplemental Material for\texorpdfstring{\\}{ }Phase compensation and rigidity in holonomic gates under local timing constraints}
\author{Kuo Hai}
\email{ron.khai@gmail.com}
\author{Junhao Huang}
\affiliation{Department of Physics and Key Laboratory of Low-dimensional Quantum Structures and Quantum Control of Ministry of Education, Hunan Normal University, Changsha 410081, China}

\maketitle
\renewcommand{\thefigure}{S\arabic{figure}}
\renewcommand{\thetable}{S\arabic{table}}
\noindent
Unlettered equation numbers refer to the article. The \href{https://arxiv.org/abs/2612.38489v1}{first preprint version} [Ref.~20 of the article] required both gates to match their spectral holonomies. We use its delay identity [Eq.~(11)], sector dynamics, reflection symmetry and short-interval estimates (Appendices B--D). Here the population returns but the phases can differ from their targets. The earlier bound for two matched gates [Eq.~(25)] does not constrain a strictly compensating pair. Section C derives the sign of each error without imposing either target. Section D realizes opposite nonzero errors with full contrast and gives a separate construction attaining the contrast-loss exponent. Sections E--G examine departures from the ideal paths, gaps and axes.
\appendix
\section{Geometry and dynamics at minimum length}\label{app:A}
\subsection{Equality at minimum projector length}
Let $P$ be a smooth rank-two projector in a finite-dimensional complex space. Use a common base projector for the two loops. Define the spectral gates by parallel transport as in Sec.~II of the article. Here $ds=2\|dP\|_{\rm op}$. In the Yang model this agrees with the field length. We first classify the equality case independently of the Hamiltonian.

Let $e^{i\theta_j}$ be the two eigenvalues of one holonomy, $-\pi\le\theta_j\le\pi$. Their shorter angular separation is $2a$. The determinant is unrestricted. The horizontal lifts $\psi_j$ of an orthonormal eigenbasis satisfy $\psi'_j=P'\psi_j$ almost everywhere in arclength, hence $\|\psi'_j\|\le1/2$. Multiply $\psi_j$ by a linear phase of total angle $\operatorname{sgn}(\theta_j)(\pi-|\theta_j|)$, taking either sign at zero. The new curve connects antipodes on the real unit sphere. The phase velocity and the original velocity are orthogonal. Thus
\[
 \pi^2\le L_i^2/4+(\pi-|\theta_j|)^2,\qquad
 L_i\ge c(\max_j|\theta_j|)\ge c(a).
\]
The last inequality follows from the circular triangle inequality. Equation (1) is insensitive to the determinant. At full spectral contrast, $a_i\ge\pi/4$ and $\sum_i\log\sin a_i\ge2\log\sin a_*$. The function $c(\arcsin e^x)$ is increasing and strictly convex here. Its second derivative in the interior has the sign of
\[
 y(\pi^2-y^2)-\pi^2\sin a\cos a,\qquad y=\pi-a .
\]
The first term is concave on $[\pi/2,3\pi/4]$ and exceeds $\pi^2/2$ at both ends. Jensen's inequality gives $L\ge2c(a_*)$. Equality forces perpendicular axes, $a_i=a_*$ and $L_i=\ell=c(a_*)$ for each loop. Both phases lie in $[-a_*,a_*]$ and have separation $2a_*$. They must be exactly $\pm a_*$.

Label the columns by $\sigma=\pm1$ with eigenphase $\sigma a_*$. Put $u=\pi s/\ell$, $c_0=1-a_*/\pi$, $s_0=\ell/(2\pi)$. Then $x_\sigma=e^{i\sigma c_0u}\psi_\sigma$ has speed at most one in $u$ and covers distance $\pi$ in time $\pi$. A minimizing spherical arc is a great semicircle, so
\[
 x_\sigma=p_\sigma\cos u+q_\sigma\sin u .
\]
At the midpoint $q_\lambda^\dagger q_\sigma=\delta_{\lambda\sigma}$. Horizontality at the start gives $p_\lambda^\dagger q_\sigma=i\sigma c_0\delta_{\lambda\sigma}$. Hence the vectors $b_\sigma=(q_\sigma-i\sigma c_0p_\sigma)/(i\sigma s_0)$ are orthonormal in the initial complement. The two fixed planes spanned by $(p_\sigma,b_\sigma)$ are mutually orthogonal. In their respective bases the lines are generated by
\[
 x_\sigma=e^{i\sigma u(s_0X+c_0 Z)}p_\sigma .
\]
In particular dimension three cannot attain equality. Two loops can use different excited vectors, with total active dimension at most six.

\subsection{Transfer to the driven system}
Suppose on the active space of a loop that
\[
 H=h(t)\id-\hbar\Omega(t)(2P-\id)/2,\qquad \Omega(t)>0 .
\]
Assume the active space is invariant throughout that loop. A completely decoupled spectator block may have arbitrary internal splitting, provided the designated spectral subspace remains isolated. Remove $h$ and use $d\tau=\Omega(t)dt$. The normalized compression is that of $2P-\id$. The duration bound is $\sum_i\int_i d\tau\le\pi N$, and $ds/d\tau\le V$. With varying gap these definitions refer to the gap clock. They need not coincide with laboratory timing or a bound on $\|\dot H\|_{\rm op}$.

In each plane $2P-\id$ equals the conjugate of $Z$ by the displayed rotation. With $\phi=2u$ it has $Z,X,Y$ coefficients $c_0^2+s_0^2\cos\phi$, $c_0s_0(1-\cos\phi)$ and $\sigma s_0\sin\phi$, respectively. This identifies the laboratory sectors of Eq.~(4), including all stops. The tangent label is $\lambda=-\sigma$. We derive Eq.~(7) below. At exact return, the second loop acts on a state in the common base space even if its excited directions differ. The same clocks realize the constructions whenever those controls are available. The stability argument in Sec.~E uses additional four-dimensional structure.

\subsection{Parallel frames and the sign convention}
In one plane let $R_\sigma=e^{i\sigma\phi(s_0X+c_0Z)/2}$ and $\phi=s/s_0$. Take the parallel basis
\[
 v_g=e^{-i\sigma\kappa s/2}R_\sigma|0\rangle,\qquad
 v_e=e^{i\sigma\kappa s/2}R_\sigma|1\rangle.
\]
Direct differentiation gives $v_g'=d v_e/2$, $v_e'=-\bar d v_g/2$ with $d=i\sigma e^{-i\sigma\kappa s}$. In particular $v_g(\ell)=e^{i\sigma a_*}v_g(0)$. Insert
\[
 \psi=e^{i\tau/2}a_\lambda v_g-e^{-i\tau/2}d b_\lambda v_e,
 \qquad\lambda=-\sigma ,
\]
in the Schr\"odinger equation. The phase derivative of $d$ gives the last term in Eq.~(7). In laboratory sector order $(\sigma=+1,-1)$, the compression has diagonal entries $1-2|b_-|^2,1-2|b_+|^2$, so $K_0=kZ$. At return the laboratory amplitude ratio is $e^{2ia_*}a_-\bar a_+=e^{i(2a_*+\Phi)}$. This fixes the sign in Eq.~(8).

The tangent coupling fixes the phase convention in Eq.~(9). Rephasing $v_e$ also rephases $d$ inversely. The sum and difference weights are not bare level populations.

The derivatives of the drift-removed amplitudes in $\tau$ are bounded by a constant times $ds/d\tau$. They therefore factor through arclength even on a stationary set of positive measure. Use $\tau(s)=\inf\{t:s(t)\ge s\}$ in gap units. For a bounded measurable function $f$,
\[
 \int f(t)s'(t)\,dt=\int f(\tau(s))\,ds .
\]
Indeed $s'(t)dt$ pushes forward to $ds$ and nonsingleton fibers have only countably many image values. Applying this substitution to the integral equations gives Eq.~(7). During a hold the drift-removed amplitudes are constant, while the clock continues to run.

\subsection{Two different timing constraints}
For a real time deformation $d\tau\mapsto(1+\eta f)d\tau$, the traceless part of the first variation of the final overlap in Eq.~(5) is $(i/2)\int f K_0\,d\tau$. The largest relative eigenphase slope over $\|f\|_1\le1$ is $\Sloc$, attained in the limit of localized profiles. If $\int f=0$ is imposed, the positive and negative parts have equal mass at most $1/2$. The slope supremum is then half the operator-norm diameter of the $K_0$ curve, by concentrating the two parts near a maximizing pair of times. It lies between $\Sloc/2$ and $\Sloc$ as $K_0(0)=0$.

For a uniform stretch $f=1$. On a circle all compressions commute. The frame $\Psi U$ is horizontal in the occupied subspace when $dU/d\tau=-iKU/2$, $U(0)=\id$. Equation (6) makes its final $U$ scalar, so at return the occupied holonomy and $G_i$ agree projectively. A delay also changes leakage according to $\id-E^\dagger E=(\id-K^2)\sin^2(\delta/2)$, where $E$ is the overlap in Eq.~(5).

\section{Exact compensation with unchanged ramps}\label{app:B}
\subsection{Three schedules at fixed ramp angles and widths}
For the perpendicular axes in Eq.~(4), full contrast requires $\sin A_1\sin A_2=1/\sqrt2$. If the first gate has phase error $v$, the second must have error
\begin{equation}\label{eq:mate}
 f(v)=2\left[\arcsin\frac{1}{\sqrt2\sin(a_*+v/2)}-a_*\right].
\end{equation}
For $v=0.080$ rad use the three targets $0,v,f(v)$. In particular $f(v)=-0.07352446559478\ldots$ rad. Choosing $-v$ would miss the compensation curve. Every root below has exact return and vanishing integrated splitting, and the compression is diagonal in a fixed sector basis throughout. These conditions impose no intermediate measurement.

In dimensionless time each gate lasts $24\pi$. Use four cells with outer azimuthal advances $t_0,t_1,t_1,t_0$, respectively. In each cell the three increments and durations are
\[
 (t,\pi/2-2t,t),\qquad (\pi s_0,\pi s_0/2,\pi s_0).
\]
The ramp shape on $0<x<1$ is $S(x)=[1+\exp(1/x-1/(1-x))]^{-1}$, with flat endpoints $0,1$. Put $y=2x-1$. Then
\[
 S'=\frac{2(1+y^2)}{(1-y^2)^2\cosh^2[2y/(1-y^2)]}\le 2
\]
by $\cosh^2 z\ge1+z^2$, with equality at $y=0$. Read $t_0,t_1$ as the exact first and fourth decimal entries of the \texttt{dphi} column of \texttt{Rbase.csv}. They are $0.3917001835492840978$ and $0.4164362938603635156$. All three clocks then have the same peak speed $2s_0\max_j(d_j/T_j)=1.00254367\ldots$, where $d_j,T_j$ are the angular increments and durations. Their thirteen waits are
\[
 (x_0,\ldots,x_5,w,x_5,\ldots,x_0),\quad
 w=24\pi-\sum_j T_j-2\sum_i x_i .
\]
In each file take the first six \texttt{wait\_before} entries as exact decimal centers. Vary only the four indices shown, counted from zero, in a closed box of radius $10^{-9}$. The other two remain fixed. The CSV files supply seeds. The central wait, reflected waits, angles and durations are reconstructed as above. The phase targets are exact, including the inverse sine in $f$.

\begin{center}\small
\begin{tabular}{lcrl}
\toprule
File & Indices & $\Phi$ & Peak enclosure\\
\midrule
Rzero ($P_0$)&4012&0&$[.0399131,.0421607]$\\
Rhigh ($P_+$)&1245&$v$&$[.0107627,.0128709]$\\
Rlow ($P_-$)&4051&$f(v)$&$[.0530408,.0551489]$\\
\bottomrule
\end{tabular}
\end{center}
At a gap frequency of 2 kHz the shortest waits are $16.96$, $29.48$, and $12.69\,\mu{\rm s}$, respectively, to two decimal places. The three peak intervals are disjoint. In particular the matched peak is more than 3.10 times the positive-shift peak for these schedules. No optimization over all wait allocations is implied.

\subsection{Propagation and the four tests}
In the laboratory sector of eigenvalue $\sigma$ of $\mathbf n_i\cdot\boldsymbol\sigma$, put $R_\sigma=\exp[i\sigma\phi(s_0X+c_0Z)/2]$. The field is $R_\sigma ZR_\sigma^\dagger$. Write the propagator as $R_\sigma Q$, starting at the identity. On a ramp of duration $T$ and increment $d$ the normalized time $x$ gives
\[
 Q_x=\tfrac i2[TZ-\sigma dS'(x)(s_0X+c_0Z)]Q .
\]
The final $R_\sigma=-\id$ cancels from relative phases. Propagate $Q=q_0\id+i\sum_{j=1}^3q_j\sigma_j$ and integrate the Pauli vector of $Q^\dagger ZQ$ in $\tau$. Two successive segments $(U,g),(V,h)$ compose as $(VU,g+\operatorname{Ad}_{U^\dagger}h)$, where the adjoint action conjugates the Pauli matrix of a vector. A wait simply rotates about $Z$ and contributes $T\hat z$ locally.

Time reflection and transposition make the full $Q$ symmetric, hence $q_2=0$. Test the two values of $q_1$, the half-difference of the two integrated $z$ components, and
\[
 \operatorname{Im}[e^{-i(2a_*+\Phi)} z_+\bar z_-],\qquad
 z_\sigma=q_{0,\sigma}+i q_{3,\sigma}.
\]
The corresponding real part exceeds $0.9999$ on every box. The tests enforce both returns, Eq.~(6) and the desired phase branch.

\subsection{Error bounds for the certificate}
The main certificate \texttt{widecert.py} uses 224-bit Arb arithmetic and Taylor degree $n=60$. Divide a ramp into 256 pieces. For the first and last four, the omitted rotation on replacing the ramp locally by a wait is at most $d e^{-62}/2$ by variation of constants. An inflation of $10^{-25}$ per component covers both propagation and the energy integral on each such piece.

Use Taylor polynomials of degree $n$ on the other pieces. On a complex disk of radius $7/512$ about a left endpoint in $[1/4,3/4]$, the exponent $1/x-1/(1-x)$ has imaginary part smaller than $0.5$ in modulus. Thus $|S|\le1$. To the left the exponent has real part greater than 2 on the disk, and to the right use the reflected bound $|1-S|\le1$. Cauchy's estimate gives $|S'|\le512$ on the disk of radius $3/256$. Since $T<2.3$, $d<1.21$, the local propagator there has norm bounded by $\exp[(T+512d)3/512]<40$. Every quaternion component is bounded by 40, and the analytic quadratic polynomials for the rotated vector by 6500. The geometric tail with ratio $1/3$ is covered by $12000/3^{n+1}$ for the endpoint and integrated components. The code sums the series for the rotated vector before integration.

Let $F$ collect the four tests, $x_c$ denote the center and $r=10^{-9}$. A displacement of unit maximum norm changes the waits by at most 16 in total absolute value, including the dependent center. Derivatives of order $j$ of a unitary product are bounded by $8^j$ by distributing the derivatives over the holds. For quadratic observables use $16^j$, and for their time integrals use $(24\pi+j)16^j$, including the variable integration weights. These bounds apply to mixed directions. Enclose each Jacobian entry by a central difference with step $\Delta=10^{-7}$ enlarged by
\[
 20000r+330000\Delta^2/6 .
\]
The inverse $B$ of the midpoint Jacobian gives $\|\id-BF'\|_\infty<0.015$ on each box and $\|BF(x_c)\|_\infty<2\times10^{-12}$. The contraction maps each box strictly inside itself. All waits in the main table exceed 0.159 gap time units. All speeds are below 2. Finally $|dk/d\tau|\le |dq/d\tau|$ since the Hamiltonian commutes with the instantaneous field. The largest sampled modulus is a lower bound at each fixed schedule. The nearest grid point adds at most $s_0d/256$ on a ramp, and nothing on a wait. Taking interval bounds over the boxes yields the table.

\subsection{Independent numerical replay}
In \texttt{trace4.py} we integrate the tangent equations using the clock of each seed. We accumulate the two weights in arclength and the signed splitting in time, including the contribution of each hold to the latter. In the order $P_0,P_+,P_-$ we find
\[
\begin{array}{c|rrr}
 &\int|b_{\rm c}|^2ds&\int|b_{\rm d}|^2ds&J(\ell)\\ \hline
 P_0&.13660880&.13660880&0\\
 P_+&.04819967&.00535418&.04284549\\
 P_-&.15052038&.18990430&-.03938392
\end{array}
\]
The code checks $\sin\Phi=2\kappa J(\ell)$ independently of the endpoint tests. The values in Fig.~1(b) are cumulative. A separate replay in \texttt{rotation.py} integrates the four-dimensional laboratory propagator and the compressed energy integral directly. Across the three pulses on their assigned axes and the rotated pair of Sec.~G the final leakage block and traceless integral have Frobenius norms below $2\times10^{-12}$ and $3\times10^{-12}$ in the reference run. Only the interval argument certifies exact roots.

\section{A quantitative sign law for arbitrary clocks}\label{app:C}
\subsection{Excitation and coherence}
Fix either loop at the length and spectral contrast of Sec.~A. We prove Eqs.~(11)--(13) for $N\ge1$ and sufficiently small $\xi=\ep VN^3$, uniformly in finite $V>0$. Constants below depend only on the target geometry. Unless indicated, integrals and norms use arclength, and primes denote its derivatives. Put
$p_\pm=|b_\pm|^2$, $k=p_+-p_-$ and $g=1-p_+-p_-$. The total excitation weight is $R^2=\int_0^\ell(p_++p_-)\,ds$.

Feasibility implies $\pi NV\ge 2\ell$, so $\ep\lesssim\xi/N^2$.

We first show $R\gtrsim N^{-1}$ using only Eq.~(7) and the initial data. Otherwise take a sequence with $NR\to0$. Then $a_\pm=1+O(R)$ uniformly. Divide the path into $\lceil16\pi N\rceil$ intervals of equal length $b\asymp N^{-1}$ using first hitting times. At most $2\pi N$ take longer than $1/2$ in $\tau$. On one of the remaining intervals $\int |b_+|^2 ds=o(b^3)$ by averaging. Pick points in its first and last quarters where $|b_+|=o(b)$. Between them $|\int Fds|\ge b\cos(1/4)/2$. Replacing $a_+$ by 1 costs $O(bR)$ and the integrated drift is $o(b^2)$. Equation (7) now contradicts the endpoint difference $o(b)$.

Define $m_\pm=b_\pm\bar a_\pm$, $z=(m_++m_-)/2$, $w=(m_+-m_-)/2$. The exact equations are
\begin{align}
 z'&=Fg/2-i\kappa w,\qquad w'=-Fk/2-i\kappa z,\nonumber\\
 k'&=2\operatorname{Re}(\bar Fw),\qquad
 4\operatorname{Re}(\bar w z)=gk .
 \label{eq:coherences}
\end{align}
The last equality uses $|m_\pm|^2=p_\pm(1-p_\pm)$. On any interval where $w\ne0$ choose a continuous argument $\theta$. Then
\begin{equation}
 |w|^2\theta'=-k\left[\tfrac12\operatorname{Im}(\bar w F)+\tfrac{\kappa g}{4}\right].
\end{equation}
In the physical clock, $|d\theta/d\tau|\le C\ep V/|w|^2$, including pauses on which $\theta$ is constant. This proves Eq.~(13). Furthermore $\|z\|_2\lesssim R$ and $\|w'\|_2\lesssim R+\ep\lesssim R$. As $w(0)=0$, both $\|w\|_\infty$ and the total variation of $w$ are at most $CR$.

\subsection{Counting excursions without tracking a phase through zero}
Take $t\ge C_0\sqrt{\xi}$ and set $\mu=tR$, initially for $\ep>0$. Retain the connected components of $|w|>\mu/2$ that meet $|w|>\mu$. Each uses at least $\mu/2$ of the total variation. Hence there are at most $C/t$ retained components, even if the zero set of $w$ is infinite.

On each such component, in gap time,
\[
 |d\theta/d\tau|\le C\ep V/\mu^2
 \le C\xi/(Nt^2)\le 1/2
\]
for a fixed sufficiently large $C_0$. The relative phase $\tau-\theta$ advances at a rate between $1/2$ and $3/2$. Cut at the zeros of its cosine. The total number of pieces is at most $C(N+t^{-1})$, including incomplete end pieces, because the total time is bounded by $\pi N$. On each piece the sign of $dk/d\tau$ is fixed almost everywhere, and
\[
 \mu\int|\cos(\tau-\theta)|\,ds
 \le\int |k'|\,ds\le2\ep .
\]
For $0<d\le1$ the part with $|\cos(\tau-\theta)|\le d$ takes time at most $Cd$, hence length at most $CVd$. The rest has length at most $2\ep/(\mu d)$. Take $d=\sqrt{\ep/(\mu V)}$. If this exceeds one, use the full piece length $O(V)$ instead. Writing $|E|_s$ for angular arclength yields
\begin{align}
 |\{|w|>tR\}|_s
 &\le C(N+t^{-1})\sqrt{\ep V/(tR)}\nonumber\\
 &\le C\sqrt\xi\,(t^{-1/2}+N^{-1}t^{-3/2}) .
\end{align}
Integrate against $2t\,dt$ up to $\|w\|_\infty/R\le C$, using the bound $\ell$ below $C_0\sqrt{\xi}$. Both powers are integrable after multiplication by $t$. We obtain
\begin{equation}\label{eq:wsmall}
 \|w\|_2^2\le C\sqrt{\xi}\,R^2 .
\end{equation}

\subsection{From transition coherences to the returned gate}
A small transition coherence alone allows a nearly fully excited state. To rule this out, pair $i\kappa z=-w'-Fk/2$ with $z$ and integrate by parts. Return gives $w(0)=w(\ell)=0$ and Eq.~\eqref{eq:coherences} gives $\|z'\|_2\le C$. Thus
\[
 \|z\|_2^2\le C(\|w\|_2+\ep R)\le C\xi^{1/4}R .
\]
Now $\sum_\pm\int p_\pm(1-p_\pm)ds=2(\|z\|_2^2+\|w\|_2^2)$. Since $R\le\sqrt{2\ell}$, this expression is uniformly small for small $\xi$. Each $p_\pm$ starts at zero and $|p_\pm'|\le1/2$. A first passage from $1/4$ to $1/2$ would contribute a fixed positive integral. Hence $p_\pm<1/2$ throughout. It follows that $R^2\lesssim\xi^{1/4}R$, or $R\lesssim\xi^{1/4}$. At $\ep=0$ applying the same bound with arbitrarily small positive tolerances would contradict $R\gtrsim1/N$.

Because $a_\pm=1+O(R)$, the difference amplitude now satisfies
\[
 \|b_{\rm d}\|_2\le\|w\|_2+O(R^2)\lesssim\xi^{1/4}R .
\]
Equation (8) gives $|e^{-i\Phi}-1|\le\kappa R^2$, selecting the near-zero branch. Equation (9) gives exactly
\[
 \sin\Phi=\kappa(R^2-4\|b_{\rm d}\|_2^2).
\]
This proves Eq.~(11). In Eq.~(1) the derivative with respect to either $\Phi_i$ at the target is $-\cot a_*$. The quadratic error in $u_{\rm act}$ is $O(r^2)$ with $r=R_1^2+R_2^2=O(\sqrt{\xi})$. Both leading shifts have the same sign. Thus the relative error is $O(\sqrt{\xi})$ even for unequal weights. Using $2-\CC_{\rm act}=u_{\rm act}^2+O(u_{\rm act}^4)$ proves Eq.~(12). 

\subsection{Logical phase and full-state sensitivity}
At a point $s$ in the unperturbed trajectory, let $E$ be the final overlap in Eq.~(5). Exact return identifies the final nominal subspace with the computational subspace. For a sector input $\lambda$ the leakage probability after a delay is therefore
\[
 1-\|E|\lambda\rangle\|^2=4p_\lambda(1-p_\lambda)\sin^2(\delta/2).
\]
Thus $l_\lambda=\sqrt{p_\lambda(1-p_\lambda)}$ is the one-sided slope of the norm of the leaked component at $\delta=0$. The probability has zero first derivative. Orthogonality of the sectors means that the peak over all inputs is $\mathcal L_{\rm pk}=\max_{\lambda,s}l_\lambda$.

For a pure input $|\chi\rangle$ with sector probabilities $w_\lambda$, the fidelity with the nominal full output is $|\langle\chi|E|\chi\rangle|^2$. Its loss divided by $\delta^2$ tends to
\begin{align*}
 \frac{1-\langle K\rangle_\chi^2}{4}
 &=\sum_\lambda w_\lambda l_\lambda^2+
   \frac{\langle K^2\rangle_\chi-\langle K\rangle_\chi^2}{4}\\
 &=\sum_\lambda w_\lambda l_\lambda^2+w_+w_-k^2 .
\end{align*}
The first term measures displacement out of the logical subspace, the second displacement within it. Four times the sum is the pure-state quantum Fisher information for the delay. The distinction is largest for $p_+=p_-$ at nonzero excitation.

Since $p_\lambda<1/2$ in the regime proved above,
\[
 2\ell\mathcal L_{\rm pk}^2\ge\sum_\lambda\int l_\lambda^2\,ds
 \ge R^2/2 .
\]
This gives $\mathcal L_{\rm pk}\ge R/(2\sqrt\ell)\gtrsim N^{-1}$ in the sign regime, without imposing Eq.~(6). In fact $p_\lambda\to0$ uniformly by the derivative bound and $R\to0$. Hence the integral in the middle is $R^2[1+o(1)]$. The excitation weight in Eq.~(11) can equally be read, to leading order, as the integrated squared leakage slope.

\subsection{A finite-time bound from the occupied subspace}
Let $Q=\Psi\Psi^\dagger$ be the occupied projector and $P_0=V_0V_0^\dagger$. Allow arbitrary spectral paths and assume exact return. In gap time the generator is $-\Gamma/2$ up to a scalar. Write $\tau_i=\int_i\Omega(t)\,dt$ for the dimensionless duration.

At a delay point let $U_f$ denote the rest of the unperturbed propagation. Since $U_fQ U_f^\dagger=P_0$ at return, the leaked component of an input $\chi$ has norm
\[
 \|(\id-Q)e^{i\delta\Gamma/2}\Psi\chi\|.
\]
The maximum one-sided slope at zero is
\begin{align}
 l_{\max}(\tau)
 &=\tfrac12\|(\id-Q)\Gamma\Psi\|_{\rm op}\nonumber\\
 &=\|\partial_\tau Q\|_{\rm op}.\label{eq:qmotion}
\end{align}
Indeed $\partial_\tau Q=i[\Gamma,Q]/2$ has only two adjoint off-diagonal blocks in the $Q,\id-Q$ decomposition. Its norm equals that of either block. On a circle this is $\max_\lambda l_\lambda$. The rest of the evolution must be unchanged.

Let $\widetilde A_i$ be the folded half-angle of the parallel holonomy of $Q_i$. Applying the single-loop argument of Sec.~A.1 to this closed path gives
\[
 c(\widetilde A_i)\le 2\int_0^{\tau_i} l_{\max}\,d\tau
 \le 2\tau_i\mathcal L_{{\rm pk},i}.
\]
If the compressions commute at different times within a gate and Eq.~(6) holds, the horizontal correction in Sec.~A.4 is scalar at the endpoint. Hence $\widetilde A_i=A_i$. When $\CC_{\rm act}=2$, the two-angle bound of Sec.~A.1 applied to the actual gates gives
\[
 2\ell\le\sum_i c(A_i)
 \le 2\pi N\max_i\mathcal L_{{\rm pk},i}.
\]
This proves Eq.~(15), with $\ell/\pi=1.4626515\ldots$. The spectral contrast need not be maximal.

For noncommuting compressions, a vanishing integral need not eliminate the ordered correction. Removing its scalar phase leaves a generator of norm at most $\ep/2$. The distance from the identity in the projective unitary group of a qubit is the folded half-angle in the operator-norm length convention. Indeed, $SU(2)$ is a unit three-sphere with antipodes identified projectively. The triangle inequality therefore gives
\[
 2\tau_i\mathcal L_{{\rm pk},i}
 \ge c\big((A_i-\ep\tau_i/2)_+\big).
\]
Now restrict again to the shortest loops with full spectral contrast and exact return, as in Sec.~IV.A of the article. Under Eq.~(10), $\ep\tau_i=o(1)$ by feasibility and $A_i\to a_*$ by Eq.~(11). Thus the maximum over gates is at least $(\ell/\pi-o(1))/N$ even without Eq.~(6). The length here integrates a slope in gap time. Section C.4 integrates its square in spectral arclength to determine the phase error.

\subsection{Finite-speed correction to the leakage bound}
Assume Eq.~(2), exact return on each loop, commuting compressions within each gate, Eq.~(6), and $\CC_{\rm act}=2$. No constraint on the spectral contrast is needed. For $0<V<\infty$ and total gap time at most $\pi N$, set $M=\max_i\mathcal L_{{\rm pk},i}$. We claim
\begin{equation}\label{eq:finiteLeak}
 M\ge\frac{2\ell}{\pi N+\sqrt{(\pi N)^2-8\ell/V}} .
\end{equation}
A drive obeying these hypotheses necessarily has a nonnegative radicand.

To see the effect of the speed limit, let $\mathcal U$ denote the full propagator of one gate, starting at the identity. In its moving frame Eq.~\eqref{eq:qmotion} reads
\[
 l_{\max}=\tfrac12\|(\id-P_0)\mathcal U^\dagger\Gamma\mathcal U P_0\|_{\rm op}.
\]
The terms from differentiating $\mathcal U$ and $\mathcal U^\dagger$ cancel. With dots denoting gap-time derivatives, the Clifford relations give
\[
 \|(\mathcal U^\dagger\Gamma\mathcal U)^{\cdot}\|_{\rm op}
 =\|\dot\Gamma\|_{\rm op}=|\dot q|\le V
\]
almost everywhere. Hence $l_{\max}$ is $V/2$-Lipschitz, including across holds. It vanishes at both ends since $Q=P_0$ there and $\Gamma$ preserves $P_0$.

Concatenate the two speed profiles over $[0,T]$ with $T=\tau_1+\tau_2$. Their common zero at the join preserves the Lipschitz bound. A peak $M$ lies at least $2M/V$ from either outer endpoint. Thus $T\ge4M/V$ and the speed stays below $\min\{M,V\tau/2,V(T-\tau)/2\}$. The two triangular regions excluded by this bound have total area $2M^2/V$. Section C.5 gives
\[
 \ell\le\int_0^T l_{\max}\,d\tau
 \le TM-2M^2/V\le \pi NM-2M^2/V .
\]
The smaller root yields Eq.~\eqref{eq:finiteLeak}. At fixed $V$ its right side is $\ell/(\pi N)+2\ell^2/[V(\pi N)^3]+O_V(N^{-5})$. This estimate uses only the outer endpoints for the area loss. We do not claim a sharp correction.

\section{Exact compensation and the optimal loss exponent}\label{app:D}

\subsection{Pulses and exact endpoint tests}
Divide the circle into $m$ cells of length $b=\ell/m$, each lasting $6\pi$ in $\tau$. Sample smooth real functions $h,k$ (in this section $k$ denotes the center control), even and odd about $\ell/2$, at each cell midpoint. The three fractions of its advance are
\[
 (L_1,L_2,L_3)=(1/4+bh/4,1/2-bh/2,1/4+bh/4).
\]
Let $D=2/V$, $d=(2,1,2)$, $\sigma=(1,-1,1)$ and $L^0=(1/4,1/2,1/4)$. The centers and widths within a cell, in gap time, are
\[
 (i+1)\pi+b^2D\sigma_i k,\qquad bDd_i,\qquad i=1,2,3.
\]
Use the smooth step $S$ of Sec.~B on each ramp and hold elsewhere. Each gate lasts $6\pi m$ and the pair uses $N=12m$. For intermediate budgets take $m=\lfloor N/12\rfloor$. The controls are defined by
\begin{align*}
 r(s)&=\sin^2(\pi s/\ell),\quad u=r'r,\quad
 f_v=-2(v''/\kappa+\kappa v),\\
 h&=\alpha f_r+\beta\cos[\kappa(s-\ell/2)],\\
 k&=\gamma f_u+\zeta\sin[\kappa(s-\ell/2)].
\end{align*}
The parity of $h,k$, the symmetric outer fractions and $S(1-z)=1-S(z)$ give $\tau(\ell-s)=6\pi m-\tau(s)$ off the hold values. Thus $F(\ell-s)=\bar F(s)$ almost everywhere. Removing the scalar trace part gives the generator
\[
 G_\lambda=\tfrac12\begin{pmatrix}
 i\lambda\kappa&-\bar F\\ F&-i\lambda\kappa
 \end{pmatrix},\qquad J=\operatorname{diag}(1,-1).
\]
Since $G_\lambda(\ell-s)=J G_\lambda(s)^t J$, reversing the ordered product under transposition gives $U_\lambda=J U_\lambda^t J$ for the full traceless propagator. Its $SU(2)$ form makes the lower off-diagonal entry real, so $t_\lambda=e^{i\lambda\kappa\ell/2}b_\lambda(\ell)$ is real. We impose $t_\pm=H_b=0$ on every schedule. To prescribe a phase $\varphi$ near zero we also set $P_b=\sin\varphi/(2\kappa)$. Here
\begin{align*}
 P_b&=\operatorname{Re}\int_0^\ell \bar b_- b_+\,ds,\\
 H_b&=\int_0^{6\pi m}(|b_+|^2-|b_-|^2)\,d\tau .
\end{align*}
The overlap identity (8) gives $\sin\Phi=2\kappa P_b$ at return. For the small excursions below, $a_\pm(\ell)\to1$ selects the branch $\Phi=\varphi$. Since $K$ is diagonal in a fixed basis, $H_b=0$ gives Eq.~(6) with commuting compressions. Restoring the scalar drift and parallel frame then gives an actual half-angle $a_*+\varphi/2$.

\subsection{Orders attained by these pulses}
For the free-phase problem take any fixed bounded parameter region containing a neighborhood of the origin. Require return and $H_b=0$, leaving $P_b$ free. For fixed $V>0$ the infimum over this family satisfies
\begin{equation}\label{eq:sharp}
 \inf\Sloc\sim M_* D b^{7/2}
 \sim\frac{9099.9113\ldots}{V N^{7/2}} .
\end{equation}
The asymptotic equivalence holds uniformly for $0<D\le D_{\max}<\infty$. We also prove existence in the larger regime $\Lambda=b(1+D^2)\to0$. There we obtain
\begin{align}
 \Sloc&=O(Db^3\sqrt{\Lambda}),\nonumber\\
 \Phi&=\kappa\ell b^2[1+O(\Lambda)]/96 .
 \label{eq:unif}
\end{align}
In particular the pair made with identical clocks obeys $\ep VN^3\to0$ at the achieved peak tolerance. Equation (12) yields
\[
 N^4(2-\CC_{\rm act})\ \longrightarrow\
 9\cot^2 a_*\,\kappa^2\ell^6 .
\]
This attains the exponent of the general contrast bound. The different, prescribed-phase problem is treated in Sec.~D.5. Optimality of the response coefficient in Eq.~\eqref{eq:sharp} refers only to the specified clocks.

\subsection{Uniform cell estimates}
In Secs.~D.3--D.5 the cell estimates assume $D>0$ and $\Lambda=b(1+D^2)\to0$. This includes fixed $V>0$ and arbitrarily fast decay of $D$. For bounded controls the ramps are eventually disjoint, the fractions positive and $2L_i/(Dd_i)\le V$. On ramp $i$ at fractional advance $z$ use $T(z)=S^{-1}(z)-1/2$.
Put $F=U+iW$, $b_+=p_1+iq_1$, $\bar b_-=p_1-iq_1$, $a_+=A+iC$, $\bar a_-=A-iC$. All four amplitudes can be complex. The modes of the main text are $b_{\rm c}=\operatorname{Re}p_1+i\operatorname{Re}q_1$ and $b_{\rm d}=i\operatorname{Im}p_1-\operatorname{Im}q_1$. In particular a small $q_1$ is consistent with leading weight in the difference mode. Then
\begin{align*}
 p_1'&=-i\kappa p_1+(UA-WC)/2,\\
 q_1'&=-i\kappa q_1+(WA+UC)/2,\\
 A'&=-(Up_1+Wq_1)/2,\quad C'=-(Uq_1-Wp_1)/2 .
\end{align*}
In a cell starting at $s_j$, put $x=(s-s_j)/b$, $\chi=b(x-1/2)$. Let $P(x)$ integrate the signs $(+,-,+)$ on successive fractions $(1/4,1/2,1/4)$ starting at zero. Then $P(1)=0$, $\int_0^1P=0$, $\int_0^1P^2=1/48$.
Here $P$ denotes a scalar primitive. Put $I_U=\int_{\rm cell} e^{i\kappa\chi}U\,ds$ and $I_W=\int_{\rm cell} e^{i\kappa\chi}W\,ds$, with the local coordinate $\chi=b(x-1/2)$ used only in this section. The drive on ramp $i$ satisfies
\begin{align*}
 U&=\sigma_i+O(b^2D^2),\\
 W/D&=b\sigma_i d_i T(z)+b^2 k+O(b^3D^2).
\end{align*}
All constants are uniform on a fixed bounded parameter set. For the centered cell coordinate $\chi$ above,
\begin{align*}
 I_U&=b^2[h+O(\Lambda)],\\
 I_W&=Db^3[k+O(\Lambda)] .
\end{align*}
Indeed the signs have zero first centered moment by symmetry. The term linear in $T$ has zero mean on each ramp. Its first centered moment contains $\sum_i\sigma_i d_i L_i^2=O(b)$, since the sum vanishes at $L^0$. The quadratic Taylor remainder of $e^{i\kappa\chi}$ is $O(b^2)$. This proves the estimates including the factor $D$ at small $D$.

The distinction between the two smallness conditions can be seen already at $h=k=0$. Write $\mu_2=\int_0^1 T(z)^2dz$. Symmetry removes the first centered moment. Expanding the cosines and using $\sum_i\sigma_i L_i^0 d_i^2=3/2$ gives
\[
 I_U=-\tfrac34\mu_2 b^3D^2+O(b^3+b^5D^4).
\]
For $D=b^{-3/4}$ the leading term has order $b^{3/2}$ even though $bD\to0$. The block estimate below uses $bD^2=o(1)$.

Use the two blocks $(p_1,A)$ and $(q_1,C)$ defined above. After removing the diagonal drift, one-cell diagonal blocks differ from identity by $O(b^2)$ and off-diagonal blocks are $O(Db^3)$. For single integrals this follows from $I_U,I_W$. Higher off-diagonal terms contain at least one $W=O(Db)$ and at least two integrations. The absolute series is bounded by the exponential series on a cell. Iterating over $\ell/b$ cells gives $p_1,A-1=O(b)$ and $q_1,C=O(Db^2)$. The absolute partial integrals $O(b),O(Db^2)$ extend the bounds to each ramp. Hence the cell oscillations of $A,C$ are $O(b^2),O(Db^3)$.

Freeze $A,C$ at the left endpoint in the amplitude equations. This costs $O(b^3)$ and $O(Db^4)$ per cell for $p_1,q_1$, respectively. The frozen $C$ in the second equation multiplies the signed $I_U$, giving $O(Db^4)$. Thus, with $Z=Z_h$, $Y=Z_k$ defined by $Z_f'=-i\kappa Z_f+f/2$, $Z_f(0)=0$, comparison with the integrated slow equations gives errors $O(b^2\Lambda),O(Db^3\Lambda)$ per step for $bZ,Db^2Y$. The homogeneous step is a rotation. Summing these errors and integrating partial ramps gives
\begin{align}
 X:=p_1/b&=Z+P/2+O(\Lambda),\nonumber\\
 Y_b:=q_1/(Db^2)&=Y+Q+O(\Lambda).\label{eq:cellsI}
\end{align}
Here $Z,Y$ use the cell entrance, $P$ is the sign primitive evaluated at the same local progress on the unperturbed fractions, and on ramp $i$
\[
 Q=\frac{\sigma_i d_i L_i^0}{2}\int_0^z T(v)\,dv .
\]
On holds use the adjacent endpoint value of $P$ and $Q=0$.

\subsection{Solving the three constraints}
For $\theta=\kappa\ell/2$, the real endpoint tests are $t_+=e^{i\theta}(p_1+iq_1)$ and $t_-=e^{-i\theta}(\bar p_1+i\bar q_1)$ at $s=\ell$. Taking real parts before subtraction isolates $q_1$ even for very small $D$. Use
\begin{align*}
 Z_{f_v}&=-v'/\kappa+iv,\quad v=r,u,\\
 e^{i\theta} Z_f(\ell)&=\tfrac12\int_0^\ell e^{i\kappa(s-\ell/2)}f(s)\,ds .
\end{align*}
Both $v$ and $v'$ vanish at the endpoints. Define
\begin{align*}
 F_1&=(t_++t_-)/(2b),\\
 F_2&=(t_+-t_-)/(2Db^2),\\
 F_4&=-H_b/(24\pi Db^2).
\end{align*}
The endpoint relations and Eq.~\eqref{eq:cellsI} give
\begin{align*}
 F_1&=c_c\beta+O(\Lambda),\quad
 F_2=-c_s\zeta+O(\Lambda),\\
 F_4&=\int_0^\ell\operatorname{Im}(\bar ZY)\,ds+O(\Lambda).
\end{align*}
Here $c_c,c_s>0$ are half the integrals of the squared cosine and sine in the controls. For the third test use $|b_+|^2-|b_-|^2=-4\operatorname{Im}(\bar p_1 q_1)$. Thus $F_4$ is the sum over cells of $b$ times the time average of $\operatorname{Im}(\bar X Y_b)$. The two inner waits have opposite $P$ values and durations $\pi+O(bD)$. Ramps occupy $O(bD)$ of a cell and $bD\le\Lambda$. The resulting Riemann sum has error $O(\Lambda)$. Integration by parts gives
\begin{align*}
 \int\operatorname{Im}(\bar Z_{f_r}Z_{f_u})\,ds
 &=-C_0,\qquad
 C_0=\frac{2}{\kappa}\int (r')^2 r\,ds
 =\frac{\pi^2}{2\kappa\ell}.
\end{align*}

Set $\alpha=\sqrt\Lambda$. Choose $|\beta|,|\zeta|\le K_1\Lambda$ and $|\gamma|\le K_2\sqrt\Lambda$. Choose $K_1$ first so the two return tests change sign on the corresponding opposite faces. The leading term of $F_4$ is $-C_0\alpha\gamma$ up to terms bounded by a constant times $|\alpha\zeta|+|\beta\gamma|+|\beta\zeta|$ and a uniform $O(\Lambda)$ error. For fixed sufficiently large $K_2$ and then small $\Lambda$, the remaining two faces have opposite signs. These estimates can all be taken on the unit parameter box. Continuity on the shrinking box follows by rescaling every ramp and wait to unit time. The Poincar\'e--Miranda theorem gives a common exact root.

At that root $Z,Y=O(\sqrt\Lambda)$, while $P,Q$ are real. Equation~\eqref{eq:cellsI} gives the peak in Eq.~\eqref{eq:unif}. For the phase, use $\int_0^1P\,dx=0$, $\int_0^1P^2dx=1/48$ and the $O(b)$ fraction changes. Then $\operatorname{Re}\int(p_1^2+q_1^2)ds=b^2\ell/192+O(b^2\Lambda)$. The near-identity branch follows from $A\to1,C\to0$. This proves Eq.~\eqref{eq:unif}.

At fixed $D$ the free-phase solutions just constructed have $b_\pm/b=P/2+o(1)$ uniformly, including partial ramps. Since $\max |P|=1/4$, their peak leakage slope obeys $N\mathcal L_{\rm pk}\to3\ell/2$. They attain the power $N^{-1}$ of Sec.~C.4. Their actual contrast is strictly below two, so Eq.~(15) is not invoked for these solutions.

\subsection{Sharp scale for exact compensation}
For fixed $V>0$, consider the infimum in Eq.~(14) on shortest loops with full spectral contrast, exact return and Eq.~(6) on each loop. We take the near-target branch $|\Phi_i|<\pi/2$ with $0<A_i<\pi/2$. If $VN^3E_{\rm comp}$ had a subsequence tending to zero, schedules within $1/(VN^4)$ of the infimum would satisfy Eq.~(10). Section C would give two positive phase errors. This contradicts the opposite-sign requirement, even without Eq.~(6).

For the converse choose a fixed $0<c<\kappa\ell/96$ and prescribe the two relative shifts
\begin{equation}\label{eq:assign}
 \varphi_1=cb^2,\qquad \varphi_2=f(cb^2)=-cb^2+O(b^4),
\end{equation}
where $f$ is the exact function in Eq.~\eqref{eq:mate}. The nonlinear correction ensures full actual contrast. Both gates have the widths in Sec.~D.1 and duration $6\pi m$. Each has its own four parameters. Add the fourth continuous test
\[
 F_3=\frac{P_b-\sin\varphi_i/(2\kappa)}{b^2}
\]
to $F_1,F_2,F_4$. For $\sigma=+1$ on loop 1 and $-1$ on loop 2, Eq.~\eqref{eq:cellsI} and the two moments of $P$ give
\[
 F_3=\Re\int_0^\ell Z^2\,ds+\frac{\ell}{192}
           -\frac{\sigma c}{2\kappa}+O(\Lambda).
\]
Indeed $\bar b_- b_+=p_1^2+q_1^2$, and the integral of the $q_1^2$ term after division by $b^2$ is $O(b^2D^2)$. At $\beta=\zeta=0$, the first term is $-d_0\alpha^2$, with
\[
 d_0=\int_0^\ell [r^2-(r')^2/\kappa^2]\,ds
     =\frac{3\ell}{8}-\frac{\pi^2}{2\kappa^2\ell}>0 .
\]
The limiting tests vanish at $\beta=\zeta=\gamma=0$ and
\[
 \alpha_\sigma=\sqrt{(\ell/192-\sigma c/(2\kappa))/d_0}.
\]
For the order $\beta,\zeta,\alpha,\gamma$ the limiting Jacobian is lower triangular with diagonal $c_c,-c_s,-2d_0\alpha_\sigma,-C_0\alpha_\sigma$. All entries on the diagonal are nonzero. Choose a small closed ball about each root with no other zero and nonzero boundary minimum of the limiting residual norm. Uniform convergence on the balls preserves the nonzero Brouwer degree by straight-line homotopy. Each finite system therefore has an exact root tending to the indicated limit. This argument uses no estimates of derivatives of the finite systems. The positivity, speed and reflection checks of Secs.~D.1 and D.3 apply on both balls. Thus the two solutions are compatible on a common time budget. Since the phases are small and the endpoints return, both gates realize the prescribed angles exactly.

At these roots $Y\to0$, $\Im Z\to\alpha_\sigma r$. The identity $k_{\rm pop}=-4\Im(\bar p_1 q_1)$ for the population difference and Eq.~\eqref{eq:cellsI} imply
\[
 \frac{\Sloc}{Db^3}\longrightarrow
 4\alpha_\sigma\max_{s,i,z}r(s)|Q_i(z)|=\alpha_\sigma I(1/2),
\]
Here $I(x)=\int_0^x S(y)\,dy$. Every ramp has the same profile in absolute value, $|Q_i(z)|=-\int_0^z T(v)\,dv/4$. The maximum is at $z=1/2$, and the cell entrances approach every slow coordinate. Since $b\sim12\ell/N$ and $D=2/V$, this proves Eq.~(14). In particular $N^2|\Phi_i|\to144\ell^2c>0$. Taking $c=0$ in the root argument recovers individually matched gates, outside the definition of $E_{\rm comp}$.

For Fig.~2 we use $c=\kappa\ell/192$. The limiting values of $VN^3\Sloc$ are $3615.775$ and $6262.706$. The infimum in Eq.~(14) also permits smaller nonzero errors. For every fixed $0<c<\kappa\ell/96$ the larger response has limiting coefficient $2(12\ell)^3 I(1/2)\alpha_-$. Take the upper limit in $N$ first, then let $c\downarrow0$. This gives
\begin{align}
 \limsup_{N\to\infty}VN^3 E_{\rm comp}
 &\le 2(12\ell)^3 I(1/2)\sqrt{\ell/(192d_0)}\nonumber\\
 &=5113.47777\ldots .\label{eq:smaller}
\end{align}
The argument uses only strictly opposite errors at each finite budget. Both limiting roots stay simple at $c=0$, so a sequence $c_N\downarrow0$ with $c_N>0$ also works by uniform convergence to that limiting map. At the other endpoint $c=\kappa\ell/96$ the positive-shift root degenerates. No uniform continuation across that endpoint is asserted.

On the two shortest loops with perpendicular axes, full actual contrast on the chosen branch requires either two matched gates or strict compensation. This follows from strict monotonicity of $\sin A_i$. Equations (11) and (14) thus also give the cubic order when either option is allowed. Equation~\eqref{eq:smaller} uses the same width rule as Fig.~2. Section D.9 improves that upper bound by changing the clock. The minimization in Secs.~D.6 and D.7 concerns only the free-phase family of Eq.~\eqref{eq:sharp}.
\subsection{A residual from the two internal waits}
From here on $D$ is bounded above and strictly positive, with no lower bound. Exact return forces $\beta,\zeta=O(b)$. First suppose $\alpha,\gamma=o(1)$. The entrance values $X_j,Y_j$ of $X,Y_b$ are $o(1)$. Within one cell $X=X_j+P/2+O(b)$ and $Y_b=Y_j+Q+O(b)$. Both imaginary parts are uniformly $o(1)$. Define
\[
 J_0=\int_0^1(z-1/2)T(z)\,dz
 =\tfrac12\int_0^1 S(x)[1-S(x)]\,dx>0 .
\]
The last identity follows by changing variables and integrating by parts.

Across ramp $i$ the imaginary increment of $Y_b$ is
\[
 \frac{\kappa b}{2}\sigma_i d_i(L_i^0)^2J_0+o(b).
\]
Indeed the drift $-i\kappa Y_b$ integrates the real primitive $Q$ with $\int_0^1\int_0^z T(v)\,dv\,dz=-J_0$. The entrance contributes $o(b)$. The equation for $C$ gives $\operatorname{Im}C=o(Db^2)$ by integrating $U\operatorname{Im}q_1-W\operatorname{Im}p_1$. In the remaining source $WA$ the oscillation of $A$ costs $O(Db^4)$ before normalization. With $A$ frozen, $\int W\,ds=O(Db^3)$ on a ramp and $\operatorname{Im}A=O(b)$. These estimates prove the increment uniformly.

At the two internal waits the cumulative increments are therefore $\pm\kappa b J_0/16+o(b)$, while $P/2=\pm1/8$. The products have the same sign. At the outer waits the cumulative increments are $o(b)$. In the time average the terms linear in $P$ times the entrance value cancel to $o(b)$ since the durations differ by at most $O(b)$. Errors in $X$ of order $b$ multiply $o(1)$ at holds. The ramps take an $O(b)$ fraction of time and have imaginary product $o(1)$. Consequently
\begin{equation}\label{eq:resid}
 F_4=-C_0\alpha\gamma+b\,\kappa\ell J_0/384+o(b).
\end{equation}
Here the weight per internal wait is $\pi/(6\pi)$ to leading order. Entrance errors of order $b$ multiply $o(1)$, and the Riemann sum of the slow product has error $o(b)$ since its derivative tends to zero. Hence at a zero,
\[
 \alpha\gamma/b\to g_0=\kappa\ell J_0/(384 C_0)>0 .
\]

\subsection{Lower bound and minimization}
Consider any exact-return, zero-integral sequence in the bounded region with $\Sloc/(Db^{7/2})$ bounded. Then $\operatorname{Im}(\bar X Y_b)=O(\sqrt b)$ uniformly. Subtract the values at the two internal waits of each cell. The difference is $\operatorname{Im}Y/4+O(b)$, so $\gamma u=O(\sqrt b)$ at all cell entrances. Density and $u\not\equiv0$ imply $\gamma=O(\sqrt b)$. Now evaluate within a ramp at fixed $Q\ne0$ near $s=\ell/2$. Since $Y=O(\sqrt b)$, $\operatorname{Im}Z=\alpha r+O(b)$ and $r$ is bounded below there, $\alpha=O(\sqrt b)$. Thus Eq.~\eqref{eq:resid} applies to all such sequences.

Along a convergent subsequence put $\alpha/\sqrt b\to A_1$, $\gamma/\sqrt b\to G_1$. Then $A_1G_1=g_0$. Simultaneous sign reversal leaves the limiting peak unchanged, so take $A_1>0$. Conversely for any fixed $A_1>0$ prescribe $\alpha=A_1\sqrt b$. The face argument above works with $K_1 b,K_2\sqrt b$ and yields exact roots with $G_1=g_0/A_1$ in the limit.

By uniformity in Eq.~\eqref{eq:cellsI} and density of the cells, the scaled peak tends to $4\max|(P/2)G_1u-QA_1r|$. Put $B(z)=-\int_0^zT(v)dv$. All three ramps have $|Q|=B(z)/4$. At fixed progress $z$ their largest $|P|$ is $\max(z,1-z)/4$. Reflecting the slow coordinate changes the sign of $u$ at fixed $R=r(s)$. Since $B(1-z)=B(z)$, the limiting peak is
\begin{align*}
 M(A_1)=\max_{\substack{0\le R\le1\\1/2\le z\le1}}
 \left[A_1 R B(z)+\frac{\pi g_0}{A_1\ell}zR^{3/2}\sqrt{1-R}\right].
\end{align*}

Write $I(x)=\int_0^x S(y)dy$. There is a unique $p_*\in(0,1/2)$ with $I(1/2+p_*)=2p_*S(1/2+p_*)$ since the difference decreases strictly through zero. Set
\[
 R_*=\tfrac56,\quad z_*=S(1/2+p_*),\quad
 A_*^2=\frac{\pi g_0\sqrt5}{6\ell p_*}.
\]
At this pair of coordinates the two terms are equal for $A_1=A_*$, using $B(z_*)=I(1/2+p_*)-p_*z_*$. Their sum at the fixed pair therefore bounds $M(A_1)$ below by its value there at $A_*$.

To show that this value is attained globally, put $v=\pi g_0\sqrt{R(1-R)}/(A_*^2\ell)$. Monotonicity gives $p_*\le2I(1/2)\le\log(2)/4$ by $S(x)\le[1+\exp(8(1/2-x))]^{-1}$ for $x\le1/2$. Thus $v\le3p_*/\sqrt5<1/4$. Maximizing in $z$ gives $T(z)=v$, leaving $A_* R I(1/2+v)$. This increases up to $R=1/2$ and is strictly concave on the right half. Indeed $2v'+Rv''<0$ there and $R(v')^2/(-2v'-Rv'')\le v$. Since $S'/S\le4$ on the right half, the second derivative has the claimed sign. The first derivative vanishes at $R_*$. This proves
\[
 M_*=\tfrac56 A_*I(1/2+p_*)=0.00365472945\ldots .
\]
Converting $Db^{7/2}$ using $b=12\ell/N$ gives Eq.~\eqref{eq:sharp}. The integral formulas define the constants. Decimal values are numerical quadratures.

\subsection{Numerical checks at common widths}
Figure 2 uses $V=2$ and $m=16,32,\ldots,4096$ in powers of two. For the free-phase curve fix $\alpha=A_*\sqrt b$ and solve the three equations for $\beta/b,\gamma/\sqrt b,\zeta/b$ at 96 Runge--Kutta steps per ramp. For the two prescribed phases, \texttt{compensate.py} uses \texttt{scaled.cpp} to solve four tests at 192 steps per ramp in the scaled coordinates $p_1/b,q_1/(Db^2),A,C/(Db^2)$. The signed integral uses $\Im(\bar X Y_b)$ to avoid subtracting nearly equal populations.

We then propagate both original sectors in gap time with \texttt{cell.cpp}, treating holds exactly and using 384 steps per ramp. At the 27 stored solutions the largest terminal leakage amplitude sum is below $1.5\times10^{-12}$, $|H_b|$ below $2.9\times10^{-11}$ and the discrepancy in Eq.~(9) below $7.4\times10^{-13}$. The maximum absolute half-trace for the compensating pair is below $1.6\times10^{-11}$. Relative changes in the sampled logical peaks from 192 to 384 steps are below $4.2\times10^{-5}$. We evaluate $2-\CC_{\rm act}$ as $2u_{\rm act}^2/(1+\sqrt{1-u_{\rm act}^2})$. At $m=4096$ the free-phase scaled response is $40.99$, so these data do not locate a universal threshold.

The archive includes two additional checks at the same widths. Individual matching gives $f_{\rm d}=1/2$. With $\alpha=\sqrt b$ and only the three return and integral tests, $f_{\rm d}$ falls from $0.522$ to $0.475$ between $m=64$ and $128$, reversing the sign. All these points illustrate finite trajectories. Exact asymptotic existence follows from the continuous root arguments.

\emph{Computational methods.} The authors designed the controls and checks. They used OpenAI ChatGPT and Codex to assist with derivations and with code for propagation, root finding, interval calculations and plotting. The checks included hand calculations of the analytic identities, interval enclosures for the fixed schedules in Secs.~B and G.6, and direct evolution under Eq.~(2). The separate script \texttt{laboratory.py} propagates the four-level Hamiltonian by DOP853 on ramps and exact exponentials on holds. It checks Eq.~\eqref{eq:qmotion} against the compression spectrum, replays Secs.~B and G.6 and composes gates without reset at $m=16,32,64$. The compensating pairs give absolute relative half-traces below $1.6\times10^{-11}$.

At $m=64,256,1024$, \texttt{limits.py} tests $D=b^5$, $D=b^{-1/4}$, shifts of order $b^4$ at $D=1$ and the targets of Sec.~G.6. A 192-step replay of 96-step fits gives normalized residuals below $4.6\times10^{-8}$. Differences below integration error are unresolved. Existence follows from the degree argument.
\subsection{Alternating ramp phases for strict compensation}
The ramps in Sec.~D.1 are separated by $\pi$ within a cell but by $4\pi$ across its boundary, measured between nominal centers. We can place every successive center $\pi$ after the last if we allow the drive to change sign from one cell to the next. The cell duration then drops from $6\pi$ to $3\pi$. A separate change of the ramp widths uses the available speed up to a relative error $O(b)$. Together the two changes give, at any fixed $V>0$,
\begin{align}
 \limsup_{N\to\infty} VN^3 E_{\rm comp}(N,V)
 &\le (6\ell)^3 I(1/2)\sqrt{\ell/(192d_0)}\nonumber\\
 &=319.59236074478\ldots .\label{eq:alternate}
\end{align}
This is a constructive bound. The optimal coefficient over unrestricted schedules is unknown.

\emph{Timing and reflection.}
Take the largest odd $m\le N/6$ and $b=\ell/m$. Use the functions $h,k$ of Sec.~D.1 sampled at cell midpoints, with values $h_j,k_j$. On fixed small closed balls around the two limiting roots of Sec.~D.5 choose a constant $H>\sup|h|$. Define
\[
 e_j=(-1)^j,\quad 0\le j<m,\qquad
 \widehat D=(1+Hb)/V .
\]
For $i=1,2,3$ keep $\sigma=(1,-1,1)$ and $d=(2,1,2)$. The fractions, absolute centers and widths are
\begin{align*}
 L_1=L_3&=(1+be_jh_j)/4,\quad L_2=(1-be_jh_j)/2,\\
 \tau_{ji}&=3\pi j+(i-\tfrac12)\pi+b^2\widehat D e_j\sigma_i k_j,\\
 T_i&=b\widehat D d_i .
\end{align*}
The fractions are positive for small $b$. All waits are positive, with limiting end waits $\pi/2$ and interior separations $\pi$. Since $\max S'=2$, the speed on ramp $i$ is at most $2L_i/(\widehat D d_i)\le V$. The smooth controls use time $3\pi m$ per gate, so $6\pi m\le\pi N$ including all waits.

Odd $m$ gives $e_{m-1-j}=e_j$. Reflection sends $\tau$ to $3\pi m-\tau$ and $F$ to $-\bar F$. Rephase both excited amplitudes by $\widetilde b_\lambda=-i b_\lambda$ and take $\widetilde F=-iF$. Then $\widetilde F(\ell-s)=\overline{\widetilde F(s)}$ almost everywhere. The ground amplitudes, $\bar b_- b_+$ and both populations are unchanged. The transpose argument in Sec.~D.1 gives two real return tests in this convention.

\emph{Accumulation over all cells.}
Use the rephased variables in Sec.~D.3 and set $\widehat\Lambda=b(1+\widehat D^2)$. On a ramp, $U+iW=\widetilde F$ obeys
\begin{align*}
 U&=e_j\sigma_i+O(b^2\widehat D^2),\\
 W/\widehat D&=b e_j\sigma_i d_i T(z)+b^2 k_j+O(b^3\widehat D^2).
\end{align*}
The leading real drive has mean $\sum_i e_j\sigma_i L_i=bh_j$, independent of the alternating sign. Reflection within the fractions makes its first centered moment vanish. The term with $T$ has zero mean on each ramp and $\sum_i e_j\sigma_i d_iL_i^2=O(b)$. Thus the integrals of Sec.~D.3 satisfy
\[
 I_U=b^2[h_j+O(\widehat\Lambda)],\qquad
 I_W=\widehat D b^3[k_j+O(\widehat\Lambda)] .
\]
These estimates are uniform on the chosen balls. They use no differences between neighboring signs. The diagonal and off-diagonal block estimates of Sec.~D.3 apply cell by cell. Freezing $A,C$ at entry gives errors $O(b^2\widehat\Lambda)$ and $O(\widehat D b^3\widehat\Lambda)$ for the two slow updates. The drift is a rotation. Summing over $m$ steps and including partial ramps gives
\begin{align*}
 X=p_1/b&=Z+e_jP/2+O(\widehat\Lambda),\\
 Y_b=q_1/(\widehat D b^2)&=Y+e_jQ+O(\widehat\Lambda).
\end{align*}
Here $Z,Y$ are the same slow solutions as in Eq.~\eqref{eq:cellsI}. Both oscillatory parts vanish at cell boundaries. The sign change therefore contributes no boundary term.

\emph{Simultaneous recovery.}
Use the two targets in Eq.~\eqref{eq:assign} with $0<c<\kappa\ell/96$. Define $F_1,F_2$ with the rephased returns and $\widehat D$, and keep $F_3$ unchanged. Since $\int_0^1 P=0$ and $\int_0^1 P^2=1/48$, the cell sign drops out of the leading phase test. For $H_b$ integrated up to $3\pi m$, set
\[
 F_4=-\frac{H_b}{12\pi\widehat D b^2}
     =b\sum_j\langle\Im(\bar X Y_b)\rangle_j ,
\]
where the brackets average over $3\pi$ in gap time. The two inner waits have opposite values of $P$ and differ in duration by $O(b\widehat D)$. On every wait $Q=0$. The ramps occupy a fraction $O(b\widehat D)$. Hence $F_4=\int\Im(\bar ZY)\,ds+O(\widehat\Lambda)$.

The four tests converge uniformly to the map of Sec.~D.5. Its degree on each ball is nonzero. Consequently both gates return exactly with their prescribed phases and with zero integrated splitting. The rephasing has no effect on the recovered logical gates. Since $a_\pm(\ell)\to1$, the targets lie on the desired branch and the two orders have full actual contrast. At the roots $Y\to0$ and $\Im Z\to\alpha_\sigma r$. Taking the absolute peak removes $e_j$, so $\Sloc/(\widehat D b^3)\to\alpha_\sigma I(1/2)$. Now $Nb\to6\ell$ and $V\widehat D\to1$. Taking the larger response and then $c\downarrow0$ proves Eq.~\eqref{eq:alternate}. The limiting roots stay simple at zero, so a positive sequence $c_N\to0$ also works. The factor of 16 relative to Eq.~\eqref{eq:smaller} comes from the cube of the cell duration ratio and the factor of two in the width scale.

\emph{Direct checks.}
For $V=2$, $H=2$ and $c=b\kappa\ell/192$, the larger sampled $VN^3\Sloc$ at $N=6m$ is $339.52$, $324.53$ and $320.82$ for $m=257,1025,4097$. The script \texttt{alternating.py} fits at 160 steps per ramp and replays at 320. At $m=17,65$, \texttt{laboratory.py} also propagates Eq.~(2) for this choice and for $c=\kappa\ell/192$. It composes the two full propagators without resetting the state. Across the four pairs the absolute half-trace of the logical-input overlap is below $3\times10^{-11}$. These finite checks use floating-point arithmetic. The existence proof uses the continuous maps above.

\section{Stability for nearly shortest four-level loops}\label{app:E}
\subsection{Statement and spectral reduction}
We now allow small errors in both the spectral task and population return in the coherent four-level model. All limits are simultaneous. Let $R_i^2$ be the integral in arclength of the total excited population of the two columns. The Clifford relations in Eq.~(2) give $\tr P[dP(u),dP(v)]=0$. Thus the determinant connection is flat and $\det W_i=1$ by simple connectivity of the sphere. Write the eigenphases as $\pm\alpha_i$, $0\le\alpha_i\le\pi$, and $a_i=\min(\alpha_i,\pi-\alpha_i)$. Let $\mathcal U_i$ be the full final propagator of loop $i$ and $P_0=V_0V_0^\dagger$. Put $\eta=\max_i\|(\id-P_0)\mathcal U_i P_0\|_{\rm op}$. Use the two full outputs of $\mathcal U_2\mathcal U_1$ and $\mathcal U_1\mathcal U_2$ for a common input supported on $P_0$. Let $\mathcal D$ be their maximum trace-norm difference, without an intermediate projection or reset.

\noindent\textbf{Stability proposition.} Assume $N\to\infty$, $\ep VN^3\to0$, $L-L_*=o(N^{-2})$, $u_{\rm sp}=o(N^{-2})$ and $\eta=o(N^{-1})$. Then
\begin{align}
 2-\mathcal D
 &=\cot^2 a_*\,\Big(\sum_i\kappa_iR_i^2\Big)^2[1+o(1)]
 \gtrsim N^{-4},\label{eq:stable}
\end{align}
where $\kappa_i=2(\pi-\alpha_i)/L_i$. In particular $u_{\rm sp}=o(N^{-2})$ is equivalent to $2-\CC_{\rm sp}=o(N^{-4})$. No commutation, integrated cancellation or uniform bound on the number of stops is assumed.

\emph{Spectral reduction.} Equation~(1) implies
\[
 \sum_i\log\sin a_i\ge 2\log\sin a_*+\tfrac12\log(1-u_{\rm sp}).
\]
Each $a_i$ is at least $\pi/4-o(N^{-2})$. Strict convexity from Sec.~A extends a little below $\pi/4$. The supporting line at $\log\sin a_*$ bounds the sum of the two phase costs below by $L_*-o(N^{-2})$. Equality in the limit therefore gives $a_i\to a_*$, $\alpha_i=a_i$ eventually and asymptotically orthogonal axes. Each nonnegative excess $L_i-c(\alpha_i)$ is $o(N^{-2})$. Also $\ep=o(N^{-2})$ since $\pi NV\ge L$.

\subsection{Tangent estimate}
In this section $\ell$ denotes the actual single-loop length. Work on a common rescaled interval when taking subsequences. Choose parallel frames $V_\pm$ for the two instantaneous spaces with $V_+(0)=V_0$.
Use a Levi--Civita parallel tangent basis on $S^4$. The map $D(v)=V_-^\dagger\Gamma(v)V_+$ is constant in these frames because derivatives of $V_\pm$ contribute diagonal blocks of a tangent Clifford matrix, hence vanish, and the normal part of $\dot v$ drops out. Choose $V_-$ initially by applying the first tangent Clifford matrix to $V_+$. The images of the remaining three basis vectors are anticommuting skew-Hermitian unitaries. They are traceless by conjugation with one another. Thus the ambient tangent space maps isometrically onto the real quaternions $\mathbb H=\operatorname{span}_{\mathbb R}\{\id,i\sigma_j\}$ in the norm $\|M\|^2=\tr(M^\dagger M)/2$.
For $d=D(q_s)$ one has $V_{+,s}=V_-d/2$, $V_{-,s}=-V_+d^\dagger/2$ almost everywhere. In the integral estimates below we use Frobenius norms for matrices, with the normalization above for quaternion coordinates.
Choose $w$ with $Ww=e^{i\alpha}w$. For the horizontal lift $\psi=V_+w$ use the frequencies $\omega_j=(2\pi j+\alpha)/\ell$ and Fourier coefficients $v_j$. The endpoint twist permits the $H^1$ expansion. Unit norm, horizontality and speed $1/2$ give
\begin{align*}
 \sum |v_j|^2&=1,\quad \sum\omega_j|v_j|^2=0,\\
 \sum(\omega_j-\omega_0)&(\omega_j-\omega_{-1})|v_j|^2\\
 &=\tfrac14-\alpha(2\pi-\alpha)/\ell^2=o(N^{-2}).
\end{align*}
Off $j=0,-1$ the weights dominate a uniform multiple of $1+\omega_j^2$. The two retained modes $p_2$ thus satisfy $\|\psi-p_2\|_{H^1}=o(N^{-1})$.

Let $d=D(q_s)$ in these frames. The map $\mathcal J:Q\mapsto Qw$ is a real isometry from $\HH$ to $\mathbb C^2$. From $2\psi_s=V_-dw$ we get $d_0=\mathcal J^{-1}(2V_-^\dagger p_{2,s})$ with $\|d-d_0\|_2=o(N^{-1})$. For $\omega_\Sigma=\omega_0+\omega_{-1}$,
\[
 p_{2,ss}=i\omega_\Sigma p_{2,s}+\omega_0\omega_{-1}p_2 .
\]
Let $\mathcal R=\mathcal J^{-1}i\mathcal J$. This is right multiplication by the imaginary unit taking $w$ to $iw$ because the quaternionic matrices commute with the complex scalar $i$. Since $V_{-,s}=-V_+d^\dagger/2$, differentiation almost everywhere gives
\begin{align*}
 \mathcal J(d_{0,s}-\omega_\Sigma\mathcal R d_0)
 &=-d V_+^\dagger p_{2,s}
   +2\omega_0\omega_{-1}V_-^\dagger p_2 .
\end{align*}
The right side is $o(N^{-1})$ in $L^2$ by $V_+^\dagger\psi_s=V_-^\dagger\psi=0$. Removing the constant rotation and integrating gives $\|d_0-e^{s\omega_\Sigma\mathcal R}d_0(0)\|_\infty=o(N^{-1})$. The rotation preserves norm, and $|d|=1$ almost everywhere, so $\big||d_0(0)|-1\big|=o(N^{-1})$ by the $L^2$ comparison. Normalizing gives
\begin{align*}
 d_*&=Q\exp(\kappa\ii s),\quad \kappa=|\omega_\Sigma|,\quad |Q|=1,\\
 D_*&=d_*^\dagger d,\qquad \delta=\|D_*-\id\|_2=o(N^{-1}),
\end{align*}
Here $\omega_\Sigma<0$, so $\ii w=-iw$, and $\kappa$ stays bounded away from zero.

\subsection{Matrix coherences}
Write $V_+^\dagger\Psi=e^{i\tau/2}A$ and $V_-^\dagger\Psi=-e^{-i\tau/2}d_* B$. With $F=e^{i\tau(s)}$,
\begin{align}
 A_s&=-\bar F D_*^\dagger B/2,\nonumber\\
 B_s&=F D_* A/2-\kappa\ii B .\label{eq:interaction}
\end{align}
As in Sec.~A, arclength substitution works on arbitrary stationary sets. Here $A(0)=\id$, $B(0)=0$ and $R=\|B\|_2$. The final $A$ can have a nonscalar polar rotation. Put $f=\tr(A^\dagger A)/2$.
We first have $R\gtrsim1/N$. Otherwise take $R=o(N^{-1})$, whence $A=\id+O(R)$ uniformly. Divide the loop into $\lceil16\pi N\rceil$ equal arclength bins of width $b\asymp N^{-1}$ using first hitting times. At most $2\pi N$ bins take more than $1/2$ in $\tau$. Among the remaining bins of duration at most $1/2$, averaging gives a bin with
$\int(|B|^2+|D_*-\id|^2)\,ds=o(b^3)$. Choose points in the outer quarters with $|B|=o(b)$. Between them $|\int F\,ds|\ge(b/2)\cos(1/4)$. In the integrated $B$ equation, replacing $D_*A$ by $\id$ costs $O(bR)+\sqrt b\,o(b^{3/2})$, and $\int |B|\,ds=o(b^2)$. This contradicts the $o(b)$ endpoint difference.

Let $M=BA^\dagger$, and denote its complex traceless part by $M_\perp$. The singular values implied by $\|K_0\|_{\rm op}\le\ep$ give $A^\dagger A=f\id+O(\ep)$ and $B^\dagger B=(1-f)\id+O(\ep)$, also with factors reversed, since $K=2A^\dagger A-\id$ and $A^\dagger A+B^\dagger B=\id$. In particular $M^\dagger M=f(1-f)\id+O(\ep)$ and $2(1-f)=\|B\|_{\rm F}^2$. Differentiation gives
\begin{align*}
 M_s&=F(2f-1)D_*/2-\kappa\ii M+O(\ep),\\
 \|(M_\perp)_s\|_2&\lesssim R+\delta+\ep .
\end{align*}
Putting $z=\tr M/2$, we will show
\begin{equation}
 R\to0,\quad M_\perp=o_{L^2}(R),\quad
 B=z\id+o_{L^2}(R) .
 \label{eq:scalarB}
\end{equation}
Suppose $\|M_\perp\|_2/R$ stays bounded below on a subsequence. The derivative estimate and $\delta+\ep=o(R)$ give a uniform $H^1$ bound on $M_\perp/R$. Extract a uniformly convergent subsequence with nonzero limit, as well as limits of the unit quaternions and the Lipschitz blocks. If $R\to0$, $f\to1$ uniformly because $A-\id=O(R)$. Otherwise consider the interval up to the first hit of $f=3/4$ in the limit, or the entire loop if there is no hit. A scalar limiting $M$ throughout that interval would give $0=-\kappa\ii M$ in the traceless equation in distributions, since the traceless part of $F(2f-1)D_*$ vanishes in $L^2$. Thus $f(1-f)=0$ and $f=1$ throughout by continuity. This excludes a first hit and, if there is no hit, contradicts positive limiting $R$. In either case there is a fixed interior interval of positive length and an imaginary quaternion basis element $E$ such that
\[
 |(M_\perp)_E|\ge c_M R,\qquad 2f-1\ge c_M>0 .
\]
The coefficient is complex in the complexification of the real quaternion basis.
\subsection{A short interval of forced motion}
Divide this interval into $\lceil K_bN\rceil$ bins for a large fixed $K_b$. Choose a small fixed $\eta_0<1/2$ and then $K_b>4\pi/\eta_0$. At most $\pi N/\eta_0$ bins take more than $\eta_0$ in $\tau$. For each squared norm below, at most a quarter of all bins exceed four times its mean integral per bin. Thus a short bin survives both selections, of width $b\asymp N^{-1}$ satisfying
\[
 \int_{\rm bin}|B|^2ds=O(R^2b),\qquad
 \int_{\rm bin}|D_*-\id|^2ds=o(b^3).
\]
At one point $|B|\lesssim R$ by the first average. Since $\|B_s\|_\infty$ is bounded and $b=O(R)$, this holds throughout the bin. Freeze $e_0=d_*$ at entry and let $e=e_0 E$. Since $\|d-d_*\|_{L^1({\rm bin})}=o(b^2)$ and $d_*$ has bounded speed, freezing it costs $O(b^2)$ in $L^1$. Writing $d_e,d_{e_0}$ for real components,
\[
 \int_{\rm bin}(|d_e|+|d_{e_0}-1|)\,ds=O(b^2).
\]
The coherence $C=-e^{-i\tau}d_*M=X+iY$, $X,Y\in\HH$, has complex $e$ component of modulus $\gtrsim R$ at entry.

Reset $\tau=0$ at entry for the local time variable. With $D_\tau=d\,ds/d\tau$, the block equations imply
\begin{align*}
 C'&=-iC+(1-2f)D_\tau/2+O(\ep|D_\tau|),\\
 C^\dagger C&=f(1-f)\id+O(\ep).
\end{align*}
Indeed the forcing before approximation is $(B_0B_0^\dagger D_\tau-D_\tau A A^\dagger)/2$ with $B_0=V_-^\dagger\Psi$. The traceless term in $C^\dagger C$ has operator norm $2|X\wedge Y|$ by the quaternion product rule. Solve $Z''+Z=(2f-1)D_\tau/2$ with initial data $(Y,-X)$. Variation of constants gives $(Z,Z')=(Y,-X)+O(\ep b)$ without differentiating the error. Here the integrated perturbation is $O(\ep\int|D_\tau|d\tau)=O(\ep b)$, including on holds. Set $x=\tan\tau$, $y=Z/\cos\tau$. Then $y_x=Z'\cos\tau+Z\sin\tau$, $y\wedge y_x=Z\wedge Z'$ and $y_{xx}=(Z''+Z)\cos^3\tau$. Thus
\begin{equation}
 y_{xx}=a\,d\,s_x,\quad a=(2f-1)\cos\tau/2,\quad
 |y\wedge y_x|\lesssim\ep .
\end{equation}
Here $|a|\gtrsim1$ with fixed sign and $0\le s_x\le V$.

Write $u=y_e$, $w=y_{e_0}$ with primes now in $x$. Both functions and their derivatives are $O(R)$ by the bound on $B$. At entry $|u(0)|+|u'(0)|\ge c_uR$ for a fixed $c_u>0$ inherited from the earlier interval. Fix $\eta_0$ small enough that $\tan\eta_0<1/2$ before choosing $K_b$. Since $\int|d_e|ds=O(b^2)$,
\[
 \operatorname{osc}u'\le\int |a d_e|ds=O(b^2)=o(R).
\]
If $|u'(0)|<c_uR/2$, the bound on $u'$ gives $|u|\ge c_uR/8$ on the full bin. Use this bin as the integration interval.

Otherwise $|u'|\ge c_uR/4$ with fixed sign. Put $\lambda=c'Rb/V$. The strip $|u|<\lambda$ occupies at most $8\lambda/(c_u R)$ in $x$, hence at most $8c'b/c_u<b/4$ in arclength for $c'<c_u/32$. Outside the strip there are at most two intervals. One carries at least $3b/8$ in arclength. By continuity of $s(x)$ select a subinterval carrying $b/4$ there. On it $|u|\ge\lambda$ and $|u|$ is monotone.

On either selected interval $|w/u|\lesssim1$. This is immediate in the first case. In the second, put $W=uw'-wu'$. Then $|W|\lesssim\ep$ by the area bound and
\[
 \frac wu=\frac{w'}{u'}-\frac{W}{uu'},\qquad
 \frac{|W|}{|uu'|}\lesssim\frac{\ep V}{R^2 b}=o(1)
\]
since $R\gtrsim b$ and $\ep V=o(b^3)$. Use the same definition of $W$ in the first case. Since $W'=u w''-w u''$, integration by parts gives
\begin{align*}
 \big|\int a(d_{e_0}-wd_e/u)\,ds\big|
 &\le\sup|W|\left(\frac{2}{\min|u|}+\int\frac{|u'|}{u^2}dx\right)\\
 &\lesssim\ep(1+V/b)/R=o(b).
\end{align*}
Indeed, $\ep V/(bR)=o(b)$ since $R\gtrsim b$, and $\ep/R=o(b)$ by feasibility. The first case uses $\int|u'|dx=O(R)$ and the second uses monotonicity. On the other hand the fixed sign gives $|\int a\,ds|\ge (\inf |a|)b/4$, while replacing $1$ by $d_{e_0}-wd_e/u$ costs $O(b^2)$ even on the selected subinterval. This contradiction gives $M_\perp=o_{L^2}(R)$. A positive limiting $R$ would now force a scalar limiting $M$ on the whole loop, already excluded. Finally $\|B-M\|_2=O(R^2)$, which proves Eq.~\eqref{eq:scalarB}. Hence $2\int|z|^2ds=R^2+o(R^2)$.

\subsection{From a single loop to the two ordered products}
Let $\jj$ range over three orthonormal imaginary quaternion units. Differentiating $A^\dagger\jj A+B^\dagger\jj B$ gives
\begin{align*}
 &\kappa B^\dagger[\ii,\jj]B\\
 &\quad+\tfrac12\{F B^\dagger[\jj,D_*]A+
             \bar F A^\dagger[D_*^\dagger,\jj]B\}.
\end{align*}
The commutators with $D_*$ and its adjoint cost $O(\delta R)$ after integration. Let $U$ be the unitary polar factor of $A(\ell)$. Since $\|B(\ell)\|_{\rm op}\le\eta$, we have $\|A(\ell)-U\|_{\rm op}=O(\eta^2)$. Retaining the boundary term gives
\begin{align}
 U^\dagger\jj U-\jj
 &=\kappa\int B^\dagger[\ii,\jj]B\,ds
       +O(\delta R+\eta^2)\nonumber\\
 &=\tfrac12\kappa R^2[\ii,\jj]+o(R^2).
\end{align}
Set $U_0=\exp(-\kappa R^2\ii/2)$. Its conjugation of $\jj$ has precisely this first variation. Consequently $UU_0^\dagger$ commutes with all three units to $o(R^2)$. Expanding it in the complex Pauli basis bounds each nonscalar coefficient by $o(R^2)$. Unitarity makes its scalar coefficient a phase to this accuracy. By the choice of the eigenvector in the tangent estimate, $W=e^{-\alpha\ii}$ \emph{exactly}, even on a nonplanar path. Restoring the drift, $V_0^\dagger\mathcal U_i V_0$ therefore differs, up to phase, from
\[
 \widetilde G_i=\exp[-(\alpha_i+\kappa_iR_i^2/2)\ii_i]
\]
by $o(R_i^2)$. In particular a transverse axis shift of order $R_i^2$ cannot freely compensate the phase.

\emph{Composition before projection.} Put $r=\sum_i R_i^2$. For a unitary block matrix the two off-diagonal blocks have the same operator norm, since their squared singular values are those of $\id-A^\dagger A$ and $\id-AA^\dagger$ for its logical block $A$. Thus returning to the logical block through the complement costs $O(\eta^2)=o(r)$ in amplitude. The two final leakage components have norm at most $2\eta$, so their contribution to the inner product is also $O(\eta^2)$. The full inner product is uniformly within $o(r)$ of the overlap for $\widetilde G_i$, up to a common phase convention. Its minimum modulus therefore differs by $o(r)$ from the absolute half-trace for that pair. At the limiting angles and axes each angle derivative in Eq.~(1) equals $-2\cot a_*$. Keeping the actual spectral half-trace in the expansion gives
\[
 \widetilde u=u_{\rm sp}-\cot a_*\sum_i\kappa_iR_i^2+o(r).
\]
The second term dominates since $r\gtrsim N^{-2}$. The maximum of the trace norm is attained on pure inputs by convexity. Applying the pure-state formula to the minimum overlap proves Eq.~\eqref{eq:stable}.

\emph{Boundary tests.} A spectral half-trace of order $N^{-2}$ can cancel the leading shift. Use the free-phase family of Sec.~D with equal angles and choose the axes as in Sec.~IV of the main text. Rotating the two-spheres changes the axes without changing the individual clocks or costs. The squared axis overlap equals $u_{\rm sp}=\Theta(N^{-2})$, while $u_{\rm act}=0$. Also $\eta=O(N^{-1})$ alone would allow the returning and final leakage contributions to compete at leading order. We do not assert that this last sufficient condition is necessary.

The nonplanar regime is nonempty. Choose an equatorial $S^3$ containing both circles. Take the free-phase family of Sec.~D with fixed $V$, then replace each path by $\sqrt{1-\lambda^2 f^2}\,q+\lambda f e_\perp$ on $S^4$, with $e_\perp$ a unit vector normal to the equator, $f=\sin(2\phi)$ and $\lambda=N^{-5}$. The perturbation leaves the endpoints fixed and adds an independent harmonic outside the original three-plane. It changes the control and its arclength derivative by $O(\lambda)$, the length by $O(\lambda^2)$, and the ideal frame by $O(\lambda)$ by the parallel-frame equation. A constant enlargement of the speed cap suffices. Unitary comparison gives $O(N\lambda)$ changes in the actual frame and compression, which meet all the smallness requirements.

\section{When the active excitation energies split}
Keep the two circular projector paths of Sec.~A. In a four-dimensional realization let the two loops use different logical eigenbases for perpendicular axes but the same excited basis $b_\sigma$. In units of the minimum gap $\hbar\Omega$ take
\begin{align*}
 R_\sigma&=\exp[i\sigma\phi(s_0X+c_0Z)/2],\quad \phi=v\tau/s_0,\\
 H_\sigma/(\hbar\Omega)&=\Delta_\sigma R_\sigma |1\rangle\langle1|R_\sigma^\dagger,\\
 \Delta_\sigma&=1+(1+\sigma)\kappa v,\qquad \kappa=c_0/s_0 ,
\end{align*}
where $|1\rangle=b_\sigma$ in the indicated plane. The ground energy is zero. The Hamiltonian at the base is common to both loops. Including the frame derivative, the rotating-frame generator is
\[
 \Delta_\sigma\id/2+[\sigma vX-(1+\kappa v)Z]/2.
\]
The two sectors now precess at the same frequency $\omega=\sqrt{v^2+(1+\kappa v)^2}$. For each integer $m\ge2$ choose a dimensionless single-loop duration $T$ and speed
\[
 T=\sqrt{(2\pi m)^2-\ell^2}-\kappa\ell,\qquad v=\ell/T .
\]
Then $\omega T=2\pi m$ and $R_\sigma(T)=-\id$. Both columns return with amplitudes $(-1)^{m+1}e^{-i\Delta_\sigma T/2}$. Their ratio is $e^{-i\kappa\ell}=e^{2ia_*}$. Each logical gate matches, so the actual contrast equals 2.

The instantaneous excited probability in either sector is $(v/\omega)^2\sin^2(\omega\tau/2)$. The compression of $2P-\id$ is scalar. Even the eigenvalue difference of the true compressed Hamiltonian in minimum-gap units has peak $\ep_H=2\kappa v^3/\omega^2$. For $V=v$ and $N=2T/\pi$,
\[
 \ep_H VN^3=\frac{16\kappa\ell^4}{\pi^3 T\omega^2}\longrightarrow0 .
\]
The sign law can therefore fail even at fixed projector geometry and fixed minimum gap. The additional relative precession survives a vanishing splitting because $vT=\ell$. For $m=64,256,1024$ the scaled peaks are $0.52782,0.13303,0.03332$ to five decimals. The check in \texttt{verify.py} also propagates the two rotating-frame blocks.

This example changes the spectrum with the budget and uses a shrinking speed cap. At a fixed nonzero cap the scaled energy response need not vanish. The projected length per loop remains $\ell$, whereas $2\int\|\dot H\|_{\rm op}dt/(\hbar\Omega)=\Delta_+\ell$. The true energy difference integrates to $\ep_H T/2>0$. This example tests the claim based on population return alone.

\section{What can be inferred from the two outputs?}
\subsection{The two ordered products}
In laboratory axes choose $\mathbf n_1=(\hat{\mathbf x}+\hat{\mathbf z})/\sqrt2$ and $\mathbf n_2=(\hat{\mathbf x}-\hat{\mathbf z})/\sqrt2$. Exact return on the circles preserves these axes. Remove the common phases and write either ordered product as $a_0\id+i\mathbf v\cdot\boldsymbol\sigma$. For $G_j=\exp(i A_j\mathbf n_j\cdot\boldsymbol\sigma)$, Pauli multiplication gives
\begin{align*}
 a_0&=\cos A_1\cos A_2,\qquad
 v_x=\sin(A_1+A_2)/\sqrt2,\\
 v_z&=\sin(A_1-A_2)/\sqrt2,\qquad
 v_y=\pm\sin A_1\sin A_2 .
\end{align*}
The order changes only the sign of $v_y$. The half-trace of the relative gate is $u_{\rm act}=1-2v_y^2$. With $\sigma_j$ measured after preparing its $+1$ eigenstate, the expectation is $D_j=1-2\sum_{k\ne j}v_k^2$. Hence $D_X=u_{\rm act}-\sin^2(A_1-A_2)$ and $D_X+D_Z-D_Y=1-4v_y^2$. These three diagonal transfer elements agree between the orders.

\subsection{Recovering two angles from one preparation}
The observable $\bar Z$ in Eq.~(16) uses the \emph{same} $+X$ input as $\bar X$. It differs from $D_Z$, which uses a $+Z$ input. The two Bloch vectors after $+X$ preparation have components
\[
 (1-2v_y^2-2v_z^2,\;2v_xv_y-2a_0v_z,\;2v_xv_z+2a_0v_y).
\]
Averaging over the signs of $v_y$ gives $\bar X=D_X$ and $\bar Z=2v_xv_z$. Put $p=\sin^2 A_1$ and $q=\sin^2 A_2$. On the branch $\pi/4<A_i<\pi/2$,
\begin{align*}
 \bar Z&=p-q,\\
 \bar X&=1-p-q+2\sqrt{p(1-p)q(1-q)} .
\end{align*}
At fixed $\bar Z=z$ substitute $q=p-z$ and intersect the intervals $1/2<p<1$ and $1/2<p-z<1$. Both quadratic factors in the square root decrease strictly with $p$. The right side for $\bar X$ thus decreases with slope less than $-2$. A compatible reading determines $p$ uniquely by a scalar root, then $q$ and both angles. Incompatible data can lie outside the image of this map. Close to an endpoint the conversion from $p$ or $q$ to an angle can be poorly conditioned.

With $\rho=|\Phi_1|+|\Phi_2|$, the leading response is
\[
 \binom{\bar X}{\bar Z}=
 \begin{pmatrix}
 -\cot a_*&-\cot a_*\\
 \sin(2a_*)/2&-\sin(2a_*)/2
 \end{pmatrix}
 \binom{\Phi_1}{\Phi_2}+O(\rho^2).
\]
The determinant is $2\cos^2 a_*>0$. The inversion uses the calibrated geometry, a fixed phase branch and coherent return. The two means alone make no model-independent statement about order dependence.

\subsection{Fixed and optimized trace norms}
For the equal pair $v_z=0$. The output Bloch vectors for a common $+X$ input are $(1-2v_y^2,2v_xv_y,2a_0v_y)$ with opposite signs of $v_y$. Their difference has length $4|v_y|\sqrt{1-v_y^2}=2\sqrt{1-u_{\rm act}^2}$. Thus this one input attains the optimized trace norm. The two transverse components determine it without diagonalizing a relative gate. For unequal angles set $\mathbf w=(v_x,0,v_z)$ and prepare a pure input along $\mathbf w/|\mathbf w|$ if $\mathbf w\ne0$. In the rotated Bloch vector the terms odd in $v_y$ are $2v_y|\mathbf w|\hat{\mathbf y}$ and $-2a_0 v_y\hat{\mathbf y}\times\mathbf w/|\mathbf w|$. They are orthogonal, so the output distance is again $4|v_y|\sqrt{1-v_y^2}$. This gives an explicit optimal input for the compensating pair. Measure along $Y$ and along the in-plane direction perpendicular to the input. If $\mathbf w=0$, any input perpendicular to $Y$ works.

For Fig.~1(d) let $\mathbf h=(\cos\beta,0,\sin\beta)$ be the common input direction. The relative gate has scalar part $u_{\rm act}$ and its Pauli vector projected on $\mathbf h$ has modulus $2|v_y||v_x\sin\beta-v_z\cos\beta|$. The full output distance at exact return thus satisfies
\begin{align*}
 D(\beta)^2/4
 &=1-u_{\rm act}^2-4v_y^2(v_x\sin\beta-v_z\cos\beta)^2,\\
 \beta_{\rm opt}
 &=\operatorname{atan2}(\sin(A_1-A_2),\sin(A_1+A_2))
\end{align*}
for the illustrated pairs. For $+-$ the optimal tilt is $0.0841800114$ rad. Keeping $\beta=0$ gives an overlap modulus of $0.07668687$. Throughout the order test each pulse stays with its assigned axis. In the tilted basis use $\hat y$ and $(-\sin\beta,0,\cos\beta)$ as analyzers.

For $+X$ input the two outputs have the same $X$ component even at unequal angles. Thus the norm $D_\perp$ of the difference of the two transverse polarizations equals $D(0)$ in this model and
\[
 1-D(0)^2/4=u_{\rm act}^2+2\sin^2 A_1\sin^2 A_2\sin^2(A_1-A_2).
\]
This is Eq.~(17) of the article. If $0<A_i<\pi/2$, vanishing of the second term forces $A_1=A_2$. The first then vanishes only at $a_*$. Expanding gives
\begin{align*}
 2-D(0)={}&\cot^2 a_*(\Phi_1+\Phi_2)^2\\
 &+(\Phi_1-\Phi_2)^2/4+O(\rho^3).
\end{align*}
Optimization removes the second quadratic term. These statements concern a specified input. The optimal input need not be unique on the Bloch sphere. In fact a pure input perpendicular to the relative rotation axis is optimal, so two different relative axes can have a common optimal input outside the illustrated plane.

For any two full output states $\rho_{21},\rho_{12}$ define $\Delta_j=\tr[(\sigma_j\oplus0)(\rho_{21}-\rho_{12})]$ with zero assigned to leakage. A unit linear combination of the $Y,Z$ observables has operator norm one. Trace duality therefore gives
\[
 \sqrt{\Delta_Y^2+\Delta_Z^2}\le\|\rho_{21}-\rho_{12}\|_1 .
\]
This lower bound remains valid with noise and leakage, without postselection.

\subsection{An exact ambiguity when the axis directions are unknown}
Suppose only orthogonality of the two axes is known. Even the two complete density matrices obtained for a single input can coincide with those of the matched pair. We construct such a pair using only an overall rotation of the two compensated axes.

For the $+-$ schedules take $h=(\cos\beta_{\rm opt},0,\sin\beta_{\rm opt})$. The two output Bloch vectors are $r,-r$. The component along $h$ is $1-2v_y^2=0$ because $h$ is parallel to $(v_x,0,v_z)$ and $v_y^2=1/2$. Let $r_0,-r_0$ be the corresponding outputs for $00$ at $+X$, with the same convention for the first order. They are orthogonal to $\hat x$ in Bloch space. Define
\[
 B(v,w)=[v\ \ w\ \ v\times w],\qquad
 O=B(\hat x,r_0)B(h,r)^t.
\]
Both factors are orthogonal and have positive determinant. Thus $Oh=\hat x$ and $Or=r_0$. Replace $\mathbf n_j$ by $O\mathbf n_j$ in Eq.~(4). Covariance under the common conjugation $\id\otimes U_O$ gives exactly $r_0,-r_0$ at the unchanged $+X$ input. This rotation preserves the base Hamiltonian, perpendicular axes, shortest length, speed, population return and Eq.~(6). It can require the full control sphere. It changes the prescribed directions, which explains why it does not contradict the calibrated inversion.

For the schedules in Fig.~1 the rotation angle is $4.83026^\circ$, slightly larger than the optimal input tilt. In the independent laboratory calculation of \texttt{rotation.py}, the larger of the two trace-norm discrepancies between corresponding four-level outputs was below $4\times10^{-13}$.

\subsection{A test using two consecutive applications}
For a fixed pure input with unit Bloch vector $h$, let $d_j$ denote the polarization along $h$ after $j$ applications of the same product $W=G_2G_1$. The second setting uses four gates with no intermediate reset. Require identical coherent implementations with exact return. If $W$ is projectively $e^{i\omega n\cdot\boldsymbol\sigma}$, then
\[
 1-d_j=2[1-(n\cdot h)^2]\sin^2(j\omega).
\]
For $d_1\ne1$ this gives
\begin{equation}\label{eq:repeat}
 Q=\frac{1-d_2}{4(1-d_1)}=\frac{|\tr W|^2}{4}
   =\cos^2 A_1\cos^2 A_2 .
\end{equation}
Only the last equality needs perpendicular axes. A different input can be used if $d_1=1$. With observed values $d_j+e_j$, the ratio error is
\[
 \widehat Q-Q=(4Qe_1-e_2)/[4(1-d_1-e_1)] .
\]
The test becomes ill conditioned near $d_1=1$.

For perpendicular axes, known full actual contrast and $0<A_i<\pi/2$, $P=\sin^2 A_1\sin^2 A_2=1/2$. Consequently
\[
 \sqrt Q=\cos(A_1-A_2)-1/\sqrt2\le 1-1/\sqrt2 .
\]
Equality requires $A_1=A_2=a_*$. This determines whether both angles match, leaving the absolute directions untested. A measured difference between the two single-pass outputs of trace norm 2 suffices to establish full contrast. A smaller difference for one preparation does not establish a strict deficit in the optimum. The values $\sin^2 A_i$ form the unordered pair of roots of $x^2-(1+P-Q)x+P=0$. Away from full contrast one also needs the sign of $u_{\rm act}$ to infer $P$ from $\CC_{\rm act}$.

For the two indistinguishable cases above the first polarization is zero. The second is $0.65685425$ for $00$ and $0.66371960$ for the rotated $+-$. In fact $(1-1/\sqrt2)^2-Q=(1-1/\sqrt2)(A_1-A_2)^2+O((A_1-A_2)^4)$ on the full-contrast curve, whereas the calibrated $\bar Z$ varies linearly. Repeating the order doubles the required coherent duration.

\begin{figure*}[t]
\centering\includegraphics[width=.96\textwidth]{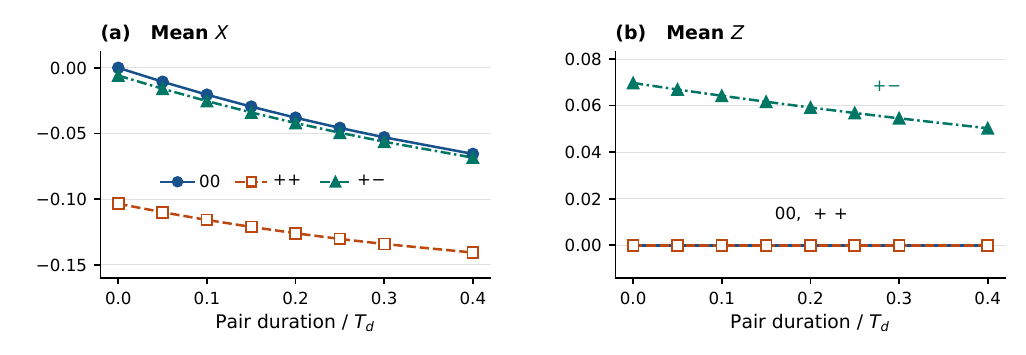}
\caption{\label{fig:readout}Single-pass polarization means for the calibrated axes of Fig.~3 under $\id\otimes Z$ dephasing alone. Both orders use the same $+X$ preparation. The two gates take 12 ms in total at a 2-kHz gap. The curves for $00$ and $++$ coincide in (b). Points give channel expectations.}
\end{figure*}
\subsection{Nearly perpendicular axes can hide both products}
Allow a small error in the angle between the axes as well as uncertainty in their absolute directions. We now keep the \emph{actual} contrast exactly maximal, with a small deficit in the spectral contrast. Two incorrect gates can then give the same ordered products as $00$ for \emph{every} input.

Write $q_0=1-1/\sqrt2$ for the scalar part of either matched product. Choose $A=a_*+0.04$, set $x=\cos A$, and define
\begin{align*}
 y&=xq_0+\sqrt{x^2q_0^2-x^2-q_0^2+1/2},\quad B=\arccos y,\\
 \cos\theta&=(xy-q_0)/(\sin A\sin B).
\end{align*}
Substitution gives $x^2+y^2-2q_0xy+q_0^2=1/2$, or equivalently $\sin^2 A\sin^2 B\sin^2\theta=1/2$. Thus both products have scalar part $q_0$, and the vector part odd under exchange has norm $1/\sqrt2$. To align the even part, set $n(t)=(\cos t,0,\sin t)$ and choose
\begin{align*}
 \gamma&=-\arg[\sin A\cos B+\cos A\sin B\,e^{-i\theta}],\\
 \mathbf n_1&=n(\gamma),\qquad \mathbf n_2=n(\gamma-\theta).
\end{align*}
The even vector part points along $+X$ with length fixed by normalization. The odd part points along the same signed $Y$ direction for each order as for $00$. This proves equality of the two ordered logical products with their respective matched counterparts up to scalar phases. Any repetition of either entire product inherits the ambiguity. Individual gate measurements can still distinguish the pairs.

\emph{Dynamical realization.} Use $P_+$ for gate 1. For gate 2 take the seed \texttt{Rextra.csv}, the same four free indices as $P_-$, and the exact target $2(B-a_*)=-73.49948997\ldots$ mrad. The interval test of Sec.~B gives contraction below $0.001447$, distance to the root below $1.11\times10^{-14}$ and a continuous peak in $[0.0530386,0.0551468]$. The shortest wait exceeds $0.1594$. The same twelve ramps thus suffice with return and Eq.~(6) on both loops. For the numerical seeds \texttt{axes.py} gives operator-norm differences below $6\times10^{-15}$ between the two corresponding isometries on logical inputs after removing a scalar phase.

The two directions are approximately $40.27704^\circ$ and $-49.96199^\circ$ measured from $+X$ toward $+Z$. Their separation is $90.23903^\circ$. Each spectral circle still has length $\ell$, but $u_{\rm sp}=\cos^2\theta$ gives $2-\CC_{\rm sp}\simeq3.03\times10^{-10}$. More generally, for this algebraic family put $\Delta=A-B$. From $\cos\Delta=q_0+\sin A\sin B(1+\cos\theta)$ and $\sin A\sin B\sin\theta=1/\sqrt2$ we obtain
\[
 \cos\theta=-\Delta^2/\sqrt2+O(\Delta^4),\qquad
 2-\CC_{\rm sp}=\Delta^8/4+O(\Delta^{10}).
\]
Exact perpendicularity excludes this ambiguity.

\emph{A sequence approaching perpendicularity.} For fixed $V>0$ choose $A=a_*+cb^2/2$ as in Sec.~D.5, with $0<c<\kappa\ell/96$ fixed. The positive square-root branch above is smooth near $a_*$ and gives $B-a_*=-(A-a_*)+O((A-a_*)^2)$ by differentiation. Hence $\Delta=cb^2+O(b^4)$ and $1-\sin\theta=O(b^8)$. From $\sin A\sin B\sin\theta=1/\sqrt2$ and $\cos B$ bounded away from zero,
\[
 2(B-a_*)=f(cb^2)+O(b^8).
\]
Replacing the second target by this exact value changes $F_3$ in Sec.~D.5 by $O(b^6)$. The same degree on the same fixed ball gives an exact second schedule. Changing the axes of the two spectral circles leaves their durations, local responses and integrated tests unchanged. The ordered logical products are identical to the matched products up to phases, while
\[
 2-\CC_{\rm sp}\sim c^8b^{16}/4,\qquad
 |\Phi_i|\sim cb^2 .
\]
The scaled peak responses tend to nonzero constants. Thus this sequence lies outside Eq.~(10), even though its spectral deficit satisfies the smallness requirement of Sec.~E. The interval certificate above is for the fixed finite example.

\subsection{Scope of the coherent inversion}
Figure~\ref{fig:readout} uses both four-level channel orders on $P_g\otimes(\id+X)/2$ without reset, where $P_g$ is the base ground-orbital projector. Average the expectations of $P_g\otimes X$ and $P_g\otimes Z$ without postselection. Add only $(M\rho M-\rho)/(2T_d)$ with $M=\id\otimes Z$. For $T_d=60$ ms, $(\bar X,\bar Z)$ is $(-0.03802,0)$ for $00$, $(-0.12599,0)$ for $++$ and $(-0.04205,0.05918)$ for $+-$. With identical schedules $\id\otimes X$ exchanges the axes, preserves the input and dissipator, and reverses the $Z$ analyzer, forcing $\bar Z=0$.

DOP853 on ramps and matrix exponentials on waits agree within $10^{-11}$ for these means and fixed-input trace norms with the extrapolated midpoint scheme in \texttt{dephase.py} (128, 256 and 512 slices per ramp). Even $00$ shifts in $\bar X$. General noisy channels need not obey Eq.~(16) or the repeated-unitary test~\eqref{eq:repeat}.